\documentclass[10pt,twocolumn]{article}
\usepackage[a4paper,margin=1.8cm,columnsep=0.6cm]{geometry}
\usepackage[T1]{fontenc}
\usepackage{lmodern}
\usepackage{graphicx,bm,booktabs,array,xcolor,amsmath,amssymb,amsthm,url}
\usepackage[ruled,vlined]{algorithm2e}
\usepackage{tikz}
\usepackage[caption=false]{subfig}
\usepackage[labelfont=bf,labelsep=space,font=small]{caption}
\usepackage[superscript,biblabel]{cite}
\usepackage{setspace,etoolbox,colortbl,placeins}
\usepackage[colorlinks=true,allcolors=blue]{hyperref}
\usetikzlibrary{arrows.meta,positioning,calc,backgrounds,fit,decorations.pathreplacing}

\definecolor{wbInk}{HTML}{1D4E89}
\definecolor{wbRed}{HTML}{9E2B3F}
\definecolor{wbGold}{HTML}{A8701C}
\definecolor{wbViolet}{HTML}{6A4C93}
\definecolor{wbBP}{HTML}{4A4A52}
\definecolor{wbGrey}{HTML}{70757E}

\tikzset{
  wbvar/.style={circle,draw=black!85,line width=1pt,fill=white,inner sep=0pt,minimum size=.36cm},
  wbchk/.style={rectangle,draw=black!80,line width=.8pt,fill=white,inner sep=0pt,minimum width=.46cm,minimum height=.24cm},
  wbedge/.style={draw=black!60,line width=1.1pt},
  wbobs/.style={draw=black!60,line width=1.1pt,dash pattern=on 3pt off 2pt},
  wbdash/.style={draw=wbGrey!70,line width=.45pt,dash pattern=on 1.6pt off 1.4pt},
}

\newcommand{\wbFont}[1]{\fontsize{#1}{\dimexpr #1pt*6/5\relax}\selectfont}
\newcommand{\wbToyGraph}{%
  \begin{scope}[font=\wbFont{14}]
  \filldraw[fill=black!5,draw=black!35,line width=.87pt] (-0.06,1.50) rectangle (4.56,3.02);
  \filldraw[fill=black!5,draw=black!35,line width=.87pt] (5.44,1.50) rectangle (10.06,3.02);
  \foreach \n/\x in {v1/.65,v2/2.30,v3/3.95,w1/6.05,w2/7.70,w3/9.35}
    \coordinate (\n) at (\x,2.52);
  \coordinate (c1) at (5,.62); \coordinate (c2) at (1.85,.62); \coordinate (c3) at (8.15,.62);
  \coordinate (ob) at (5,4.30);
  \foreach \a/\b in {v2/c1,v3/c1,w1/c1,w2/c1,v1/c2,v3/c2,w2/c3,w3/c3}
    \draw[wbedge,line width=1.23pt] (\a)--(\b);
  \foreach \a in {v1,v3,w1,w3} \draw[wbobs,line width=1.23pt] (\a)--(ob);
  \foreach \n/\l/\dx in {v1/v_1/-.3,v2/v_2/-.3,v3/v_3/-.08,w1/w_1/.24,w2/w_2/-.34,w3/w_3/.3}{
    \node[wbvar,line width=1.23pt,minimum size=.38cm] at (\n) {};
    \node[inner sep=.8pt] at ($(\n)+(\dx,-.6)$) {$\l$};}
  \foreach \c/\l in {c1/c_1,c2/c_2,c3/c_3}{
    \node[wbchk,line width=1.04pt] at (\c) {};
    \node[below=.2cm of \c,inner sep=1pt] {$\l$};}
  \node[wbchk,line width=1.04pt] at (ob) {};
  \node[right=.3cm of ob,inner sep=1pt] {observable $z$};
  \node at (0.32,3.36) {$\mathcal T_A$};
  \node at (9.68,3.36) {$\mathcal T_B$};
  \end{scope}
}

\newcommand{\wbQuad}[4]{% cx, cy, half side, dot radius
  \draw[wbdash,line width=.66pt] (#1-#3,#2+#3)--(#1+#3,#2+#3)--(#1+#3,#2-#3)--(#1-#3,#2-#3)--cycle;
  \foreach \dx/\dy in {-1/1,1/1,-1/-1,1/-1}
    \fill[wbInk] (#1+\dx*#3,#2+\dy*#3) circle (#4);
}

\newcommand{\wbToyAll}{%
  \begin{scope}[font=\wbFont{10.5}]
  \foreach \z/\y/\col in {0/3.70/wbInk,1/2.08/wbRed}{
    \node[anchor=west] at (0.0,\y) {$z=\z$};
    \foreach \s in {0,...,7}{
      \pgfmathsetmacro{\cx}{1.65+1.08*\s}
      \ifnum\s=4
        \filldraw[fill=\col!8,draw=\col,line width=1.19pt] (\cx,\y) circle (.47);
      \else
        \filldraw[fill=black!3,draw=black!30,line width=.66pt] (\cx,\y) circle (.47);
      \fi
      \wbQuad{\cx}{\y}{.17}{.075}
    }}
  \draw[wbViolet,line width=1.19pt] (1.65+1.08*4-.17,3.70+.17) circle (.135);
  \node[text=wbInk,font=\wbFont{10.5}\bfseries] (wbcorrect) at (1.65+1.08*4,4.42) {correct};
  \node[text=wbRed,font=\wbFont{10.5}\bfseries] at (1.65+1.08*4,2.89) {wrong};
  \foreach \s/\l in {0/000,1/001,2/010,3/011,4/100,5/101,6/110,7/111}{
    \ifnum\s=4 \def\wbc{wbInk}\else\def\wbc{black!75}\fi
    \node[text=\wbc] at (1.65+1.08*\s,1.28) {\l};}
  \node at (5.43,.76) {syndrome $(c_1,c_2,c_3)$};
  \end{scope}
}

\newcommand{\wbToyZoom}{%
  \begin{scope}[font=\wbFont{11.5}]
  \filldraw[fill=wbInk!7,draw=wbInk,line width=1.88pt] (0,0) circle (2.1);
  \coordinate (wbzoom) at (-1.48,1.48);   % upper left of the disc, where (b) points in
  \node[text=wbInk,font=\wbFont{11.5}\bfseries] at (0,2.48) {correct coset};
  \draw[wbdash,line width=1pt] (-1.05,.62)--(1.05,.62)--(1.05,-.62)--(-1.05,-.62)--cycle;
  \foreach \x/\y/\l in {0/.62/A,0/-.62/A,-1.05/0/B,1.05/0/B}
    \node[font=\wbFont{11},text=black!65,fill=wbInk!7,inner sep=1pt] at (\x,\y) {\(+\mathcal T_\l\)};
  \foreach \x/\y/\l/\d in {-1.05/.62/010000/.4,1.05/.62/101000/.4,-1.05/-.62/010111/-.4,1.05/-.62/101111/-.4}{
    \fill[wbInk] (\x,\y) circle (.13);
    \node at (\x,\y+\d) {\l};}
  \draw[wbViolet,line width=1.3pt] (-1.05,.62) circle (.23);
  \end{scope}
}

\newcommand{\wbSmallDisc}[4]{% centre x, colour, title, kept flags
  \filldraw[fill=#2!7,draw=#2,line width=1.3pt] (#1,0) circle (1.05);
  \node[text=#2,font=\wbFont{11.5}\bfseries] at (#1,1.42) {#3};
  \draw[wbdash,line width=.6pt] (#1-.42,.32)--(#1+.42,.32)--(#1+.42,-.32)--(#1-.42,-.32)--cycle;
  \foreach \dx/\dy [count=\k from 0] in {-.42/.32,.42/.32,-.42/-.32,.42/-.32}{
    \pgfmathtruncatemacro{\ok}{{#4}[\k]}
    \ifnum\ok=1 \fill[#2] (#1+\dx,\dy) circle (.12);
    \else \filldraw[fill=white,draw=wbGrey,line width=.8pt] (#1+\dx,\dy) circle (.12); \fi}
}
\newcommand{\wbToyCosetS}[3]{%
  \begin{scope}[font=\wbFont{10}]
  \wbSmallDisc{0}{wbInk}{correct}{#1}\wbSmallDisc{2.55}{wbRed}{wrong}{#2}
  \draw[wbViolet,line width=1.1pt] (-.42,.32) circle (.22);
  \node[font=\wbFont{12.5}] at (1.275,-1.5) {#3};
  \end{scope}
}
\newcommand{\wbToyPrune}{%
  \begin{scope}[shift={(0,0)}]\wbToyCosetS{0,1,0,0}{0,0,1,0}{$\mathcal U=\{v_2,w_1\}$}\end{scope}
  \draw[black!30,line width=.6pt] (4.55,1.75)--(4.55,-1.85);
  \begin{scope}[shift={(5.9,0)}]\wbToyCosetS{1,0,0,0}{1,0,0,0}{$\mathcal U=\{v_1,w_2\}$}\end{scope}
  \draw[black!30,line width=.6pt] (10.45,1.75)--(10.45,-1.85);
  \begin{scope}[shift={(11.8,0)}]\wbToyCosetS{0,0,0,0}{1,0,1,0}{$\mathcal U=\{v_1,v_2\}$}\end{scope}
}
\newcommand{\wbTripleGraph}[6]{%
  \coordinate (a) at (90:1.3);  \coordinate (c) at (-30:1.3); \coordinate (e) at (210:1.3);
  \coordinate (b) at (30:.43);  \coordinate (d) at (-90:.43); \coordinate (f) at (150:.43);
  \foreach \p/\q/\col in {a/b/wbInk,b/c/wbInk,a/c/wbInk, c/d/wbRed,d/e/wbRed,c/e/wbRed,
                          e/f/wbViolet,f/a/wbViolet,e/a/wbViolet, b/d/wbGold,d/f/wbGold,b/f/wbGold}
    \draw[\col,line width=1pt] (\p)--(\q);
  \foreach \n/\s in {a/#1,b/#2,c/#3,d/#4,e/#5,f/#6}{
    \ifnum\s=1
      \node[circle,fill=wbInk,draw=wbInk,line width=.9pt,minimum size=.42cm,inner sep=0pt,
            text=white,font=\small\bfseries] at (\n) {\n};
    \else
      \node[circle,fill=white,draw=wbInk,line width=.9pt,minimum size=.42cm,inner sep=0pt,
            text=wbInk,font=\small] at (\n) {\n};
    \fi}
}

\tikzset{
  wbflow/.style={-{Latex[length=1.5mm,width=1.3mm]},line width=.83pt,draw=black!70},
}
\newcommand{\wbMini}[3]{%
  \begin{scope}[shift={(#1,#2)}]
    \foreach \x in {0,1.5} \fill[black!6] (\x-.18,.57) rectangle (\x+1.18,.93);
    \foreach \n/\x [count=\k from 0] in {v1/0,v2/.5,v3/1,w1/1.5,w2/2,w3/2.5}{
      \pgfmathtruncatemacro{\cut}{{#3}[\k]}
      \coordinate (m\n) at (\x,.75);
      \expandafter\xdef\csname wbcut\n\endcsname{\cut}}
    \coordinate (mc1) at (1.25,0); \coordinate (mc2) at (.5,0); \coordinate (mc3) at (2,0);
    \foreach \a/\b in {v2/c1,v3/c1,w1/c1,w2/c1,v1/c2,v3/c2,w2/c3,w3/c3}{
      \ifnum\csname wbcut\a\endcsname=1 \draw[black!18,line width=.5pt,dash pattern=on 1pt off 1pt] (m\a)--(m\b);
      \else \draw[black!65,line width=.7pt] (m\a)--(m\b); \fi}
    \foreach \n in {v1,v2,v3,w1,w2,w3}{
      \ifnum\csname wbcut\n\endcsname=1
        \node[circle,draw=black!25,dash pattern=on 1pt off 1pt,fill=white,line width=.5pt,
              inner sep=0pt,minimum size=.2cm] at (m\n) {};
      \else
        \node[circle,draw=wbInk,fill=wbInk!25,line width=.7pt,inner sep=0pt,minimum size=.2cm] at (m\n) {};
      \fi}
    \foreach \c in {c1,c2,c3}
      \node[rectangle,draw=black!80,fill=white,line width=.6pt,inner sep=0pt,
            minimum width=.24cm,minimum height=.14cm] at (m\c) {};
  \end{scope}
}
\DeclareFontFamily{T1}{wblmeight}{}
\DeclareFontShape{T1}{wblmeight}{m}{n}{<-> ec-lmr8}{}
\DeclareFontShape{T1}{wblmeight}{bx}{n}{<-> ec-lmbx8}{}
\DeclareFontShape{T1}{wblmeight}{m}{it}{<-> ec-lmri8}{}
\newcommand{\wbHWsize}{7.2}
\newcommand{\wbHWfont}{\fontfamily{wblmeight}\fontsize{\wbHWsize}{\wbHWsize pt}\selectfont}
\definecolor{wbPanel}{HTML}{F0F0F1}
\definecolor{wbBranch}{HTML}{EEF2F7}
\tikzset{
  wbhwbr/.style={draw=wbInk,fill=wbBranch,line width=1.3pt},
  wbhwpanel/.style={draw=wbBP,fill=wbPanel,line width=1.3pt},
  wbhwblk/.style={draw=wbBP,fill=white,line width=.8pt,align=center,font=\wbHWfont,inner sep=2pt},
  wbhwflow/.style={-{Latex[length=1.9mm,width=1.8mm]},line width=1.5pt,draw=wbBP},
}
\newcommand{\wbEnsemble}{%
  \begin{scope}[font=\wbHWfont]
  \node[anchor=east,inner sep=1pt] (s) at (.05,.12) {$\mathbf s$};
  \draw[line width=1.5pt,draw=wbBP,line cap=rect] (.05,.12)--(.3,.12) (.3,1.72)--(.3,-2.53);
  \fill[wbBP] (.3,.12) circle (1.6pt);
  \foreach \k/\y/\l/\f/\u in {1/1.85/1/{0,0,1,0,0,1}/{3,6},2/.25/2/{0,1,0,1,0,0}/{2,4},4/-2.4/B/{1,0,0,0,1,0}/{1,5}}{
    \draw[wbhwbr] (.55,\y+.6) rectangle (3.55,\y-.86);
    \node[anchor=north west,inner sep=0pt] (t\k) at (.63,\y+.52) {\textbf{Branch $\l$}};
    \node[anchor=base east,inner sep=0pt,text=black!75,font=\fontfamily{wblmeight}\fontsize{6.2}{6.2pt}\selectfont] at (3.5,0 |- t\k.base) {$\mathcal U_{\l}=\{\u\}$};
    \begin{scope}[xscale=.82]\wbMini{1.25}{\y-.72}{\f}\end{scope}
    \draw[wbhwflow] (.3,\y-.13)--(.55,\y-.13);
    \draw[wbhwflow] (3.55,\y-.13)--(4.45,\y-.13) node[pos=.5,above=1pt,inner sep=1pt] {$\hat{\mathbf e}_{\l}^{(t)}$};}
  \node[inner sep=0pt,font=\small] at (2.05,-1.12) {$\vdots$};
  \draw[wbhwpanel] (4.45,2.45) rectangle (6.0,-3.26);
  \node[anchor=north west,align=left,inner sep=0pt] at (4.55,2.36) {\textbf{$q$-of-$B$}\\[-1pt]\textbf{vote}};
  \node[wbhwblk,minimum width=1.3cm,minimum height=.8cm] (cnt) at (5.225,.9) {first $q$\\converged};
  \node[wbhwblk,minimum width=1.3cm,minimum height=.8cm] (vote) at (5.225,-1.3) {vote on\\$O\hat{\mathbf e}_b$};
  \draw[wbhwflow] (cnt.south)--(vote.north);
  \node[anchor=west,inner sep=1pt] (out) at (6.25,-1.3) {$\hat{\mathbf e}$};
  \draw[wbhwflow] (vote.east)--(out.west);
  \draw[-{Latex[length=1.9mm,width=1.8mm]},line width=1.5pt,draw=wbRed,dash pattern=on 3pt off 2pt]
       (cnt.east)-|(6.25,2.85)-|(2.05,2.45) node[pos=.25,above=-1pt,inner sep=1pt,text=wbRed] {stop all branches};
  \end{scope}
}

\input{figures/wb_branches.tex}
\newsavebox{\figonelatency}
\AtBeginEnvironment{table*}{\footnotesize\setlength{\tabcolsep}{4pt}}
\SetKwFor{ForPar}{for}{do in parallel}{end}
\newtheorem{proposition}{Proposition}
\DeclareMathOperator{\rank}{rank}
\newcommand{\ind}{\mathbf{1}}
\newcommand{\TBD}[1]{\textcolor{red}{\textsf{TBD}}}
\renewcommand{\figurename}{Fig.}
\begin{document}
\twocolumn[{%
\begin{center}
{\LARGE\bfseries
Wider, not deeper: Low-latency decoding of\\[2pt]
quantum LDPC codes by pruning degenerate faults\par}\vspace{14pt}
{\large Hee-Youl Kwak$^{1}$, Sangbu Yun$^{2}$, Jaehee Kim$^{2,3}$, Youngjoo Lee$^{2,4,\ast}$,\\
Young-Ik Sohn$^{2}$, Jong Yeon Lee$^{5,6,\ast}$ and Dae-Young Yun$^{1,\ast}$}\\[6pt]
{\footnotesize $^{1}$Department of Electrical, Electronic and Computer Engineering, University of Ulsan, Ulsan 44610, South Korea.\\
$^{2}$School of Electrical Engineering, Korea Advanced Institute of Science and Technology (KAIST), Daejeon 34141, South Korea.\\
$^{3}$Department of Electrical Engineering, Pohang University of Science and Technology (POSTECH), Pohang 37673, South Korea.\\
$^{4}$Department of AI Systems, Korea Advanced Institute of Science and Technology (KAIST), Daejeon 34141, South Korea.\\
$^{5}$Department of Physics, University of Illinois Urbana-Champaign, Urbana, IL 61801, USA.\\
$^{6}$Korea Institute for Advanced Study, Seoul 02455, South Korea.\\[4pt]
$^{\ast}$Corresponding authors: Youngjoo Lee (youngjoo@kaist.ac.kr), Jong Yeon Lee (jongyeon@illinois.edu),
Dae-Young Yun (yundy@ulsan.ac.kr).}
\end{center}

\vspace{2pt}\noindent{\large\bfseries Abstract}\par\smallskip
\noindent Accurate, low-latency decoding is essential for fault-tolerant computing with quantum low-density parity-check codes.
Parallel ensembles of belief propagation (BP) decoders can avoid the accumulated latency of sequential decoders, but require diverse branches.
We introduce WideBP, an ensemble in which each branch prunes a different set of degenerate faults without losing any logical class.
The pruning changes which degenerate errors a branch keeps, turning degeneracy from an obstacle to BP into the source of ensemble diversity.
As the ensemble widens with more branches, WideBP becomes both more accurate and faster.
On the $[[144,12,12]]$ bivariate-bicycle code at $p=0.1\%$, it is more accurate than Relay-BP and decodes $29\times$ faster on average and $464\times$ faster in the worst case.
Designed as a $28$-nm ASIC decoder, WideBP reaches a logical error rate per round of $2.5\times10^{-8}$ at a mean latency of $0.24\,\mu$s per round, below the $1\,\mu$s error-correction cycle of superconducting processors.
On an ultra-high-rate $[[472,122,16]]$ code, WideBP also outperforms Relay-BP in both latency and logical error rate.
These results establish ensemble width as a route to more accurate, lower-latency quantum decoding.
\vspace{14pt}}]

\section*{Introduction}
Quantum error correction (QEC) is essential for fault-tolerant quantum computing: it protects logical qubits by encoding them into many physical qubits\cite{Gottesman,Terhal}, and large-scale quantum algorithms need logical error rates (LERs) many orders of magnitude below the physical ones\cite{GidneyEkera,Beverland}.
The surface code\cite{Kitaev,Dennis} has been the leading choice, but each code block protects only one logical qubit, at a substantial qubit overhead\cite{Fowler}.
Quantum low-density parity-check (QLDPC) codes protect many logical qubits in one code block and thereby reduce this overhead substantially\cite{GottesmanLDPC,Breuckmann,KovalevPryadko,PanteleevGood,LeverrierZemor,Mitten}.
Representative examples include the bivariate-bicycle (BB)\cite{Bravyi}, hypergraph-product (HP)\cite{TillichZemor} and recent pair-partition (PP)\cite{LeeUltra} codes.

A decoder uses the measured syndrome to infer the effect of errors on the logical qubits.
It must be accurate, and it must keep pace with the device: a syndrome arrives every QEC round, about every microsecond on superconducting processors\cite{GoogleBelow,Caune} and every millisecond on trapped ions\cite{YeMegaQuOp} and neutral atoms\cite{Bluvstein}.
If decoding throughput falls below the syndrome-generation rate, an unbounded backlog accumulates\cite{Terhal,Battistel}.
Logical operations that depend on measurement outcomes must moreover wait for the decoder, so that decoding latency limits the pace of logical computation\cite{Battistel,Skoric}.
In contrast, the computational cost of decoding is less critical than latency, since decoders run on scalable classical hardware, such as CPUs\cite{YeMegaQuOp}, field-programmable gate arrays (FPGAs)\cite{Valls,Maurer,Barter} and application-specific integrated circuits (ASICs)\cite{Barber}.

Minimum-weight perfect matching, widely used for the surface code\cite{Dennis,SparseBlossom}, requires each fault to flip at most two detectors, which does not hold for QLDPC codes.
Tesseract searches for the most likely error directly, at a high computational cost\cite{Tesseract}, and neural-network decoders learn to decode from data, which requires costly training for each code and noise model\cite{AlphaQubit,Gu,QCT,LNBP}.
Belief propagation (BP), the standard decoder of classical LDPC codes\cite{Gallager,MacKayNeal,RichardsonUrbanke}, is well suited to QLDPC codes: it passes messages on a sparse graph, with parallel updates within each iteration.
However, BP often fails to converge on quantum codes because of degeneracy: distinct errors can have the same syndrome and logical class.
BP splits its beliefs across these degenerate errors and can oscillate or settle on estimates that do not reproduce the syndrome\cite{PoulinChung,Babar,RaveendranTrapping}.

\begin{table*}[t]
\caption{\textbf{Comparison of BP-based decoders.} For the configurations listed, the columns report the stages (the maximum
number of sequential decoding stages), the parallelism $P$ (the number of BP
trials or paths that can run concurrently), the worst depth $D_{\max}$ (the
iteration cap on the critical path) and the diversity (what differs between
the trials). WideBP runs a
single stage with tunable parallelism and
degeneracy-based pruning, with its worst depth bounded by the
iteration cap of one branch.}
\label{tab:related}
\centering\footnotesize
\begin{tabular}{l c c c l}
\toprule
Decoder & Stages & Parallelism $P$ & Worst depth $D_{\max}$ & Diversity source\\
\midrule
BP-OSD\cite{Roffe,RelayBP} & $2$ & --- & $10{,}000$ & ---\\
\midrule
Relay-BP\cite{RelayBP} & $601$ & $1$ & $36{,}080^{a}$ & memory strengths\\
BP-SF\cite{BPSF} & $2$ & $100$ & $200$ & syndrome flips\\
Beam Search\cite{BeamSearch} & $21$ & $\le 128^{b}$ & $640^{c}$ & fixed bits\\
Restart Belief\cite{RestartBelief} & $5$ & $35$ & $90$ & fixed bits\\
\midrule
AutDEC\cite{AutDEC} & $1$ & $36$, $45$, $72$ & $10{,}000$ & automorphisms\\
GARI\cite{GARI} & $1$ & $24$, $48$ & $400$ & layered update orders\\
Graph-derived subcodes\cite{Tandler} & $2$ & $48$, $256$ & $20$ & added auxiliary nodes\\
Affine subcodes\cite{Wursthorn} & $1$ & $16$--$256$ & $200$ & added parity checks\\
WideBP (ours) & $1$ & $10$--$300$ & $150$ & degeneracy-based pruning\\
\bottomrule
\end{tabular}

\smallskip\raggedright $^{a}$\,$80$ iterations in the first leg, then $600$
legs of $60$ iterations. $^{b}$\,$2w$ paths at beam width $w=64$, fewer in
the first stages. $^{c}$\,$40$ initial iterations, then $20$ stages of $30$
iterations.
\end{table*}

Accurate BP-based decoders therefore add a mechanism that lets BP escape these failures; the existing ones, summarized in Table~\ref{tab:related}, fall into three lines.
The first, post-processing, adds a second decoding stage when BP fails to converge.
BP with ordered-statistics decoding (BP-OSD) finds a consistent error of high reliability by Gaussian elimination\cite{Panteleev,Roffe,EBP,AmbiguityClustering,LSD}; the telescoping decoder chains BP, Relay-BP and an exact search for the most likely error by integer programming\cite{Mitten}.
Such later stages run only after BP and add their latency on the difficult shots.
The second, sequential search, seeks high accuracy from BP alone by running it repeatedly, each run informed by earlier ones.
Relay-BP chains memory-augmented BP runs, each initialized from the marginals of the previous one\cite{RelayBP}; Beam Search repeatedly expands constrained BP paths and retains a fixed number of them\cite{BeamSearch}; and other decoders fix bits or flip syndrome bits between runs\cite{GDG,BPSF,RestartBelief}.
These dependent stages likewise accumulate on the difficult shots and lengthen the latency.

The third, ensemble decoding, runs independent branches in a single stage.
Its effectiveness depends on generating diverse branches with complementary decoding outcomes.
AutDEC obtains this diversity by applying different automorphisms of the decoding graph to the syndrome\cite{AutDEC}, but it is less accurate than the sequential searches, and its ensemble size is constrained by the available automorphisms.
GARI instead generates diversity through layered BP decoders that update the detectors in different random orders\cite{GARI}.
This ties its diversity to a layered schedule\cite{Hocevar}: with flooding, its branches would coincide.
Subcode ensembles generate diversity by adding different auxiliary nodes\cite{Tandler} or parity checks\cite{Wursthorn}, which enlarges the decoding graph of each branch.

\begin{figure*}[t]
\centering
\sbox{\figonelatency}{\includegraphics[width=.61\textwidth]{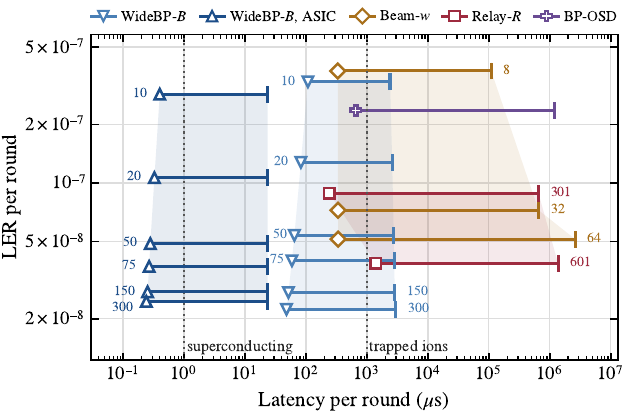}}%
\subfloat[WideBP\label{fig:intro:ensemble}]{\parbox[b][\ht\figonelatency][c]{.37\textwidth}{\centering\resizebox{\linewidth}{!}{\begin{tikzpicture}[x=1cm,y=1cm]\wbEnsemble\end{tikzpicture}}}}\hfill
\subfloat[Latency\label{fig:intro:latency}]{\usebox{\figonelatency}}
\caption{\textbf{WideBP and its latency.} \textbf{a} $B$ BP branches decode
the syndrome $\mathbf s$ in parallel. Branch $b$ runs on the decoding graph without
the faults of its pruning set $\mathcal U_b$. Once $q$ branches have
estimates that reproduce $\mathbf s$, all branches stop, and these estimates
vote by their logical class $O\hat{\mathbf e}_b$.
\textbf{b} LER per round against the latency per round on the
$[[144,12,12]]$ BB code under circuit-level noise at $p=0.1\%$, each
configuration from its mean (open marker) to its worst case (bar).
All decoders are timed on one $64$-core CPU, with the branches of WideBP in
parallel, and WideBP also on the $28$-nm ASIC decoder. WideBP reaches a lower
LER than Relay-BP, Beam Search and BP-OSD at a shorter latency, on average and in the
worst case. On the ASIC decoder, its mean latency per round is below the
${\sim}1\,\mu$s QEC round of superconducting processors.}
\label{fig:intro}
\end{figure*}

We propose WideBP (Fig.~\ref{fig:intro}), a parallel ensemble decoder that generates diversity across its $B$ BP branches by pruning a different set of faults from each branch's decoding graph.
A branch thus excludes every error that contains a pruned fault, possibly including the actual error.
However, this pruning improves ensemble accuracy owing to degeneracy.
A branch that keeps the actual error but excludes competing degenerate errors is more likely to decode the shot correctly than unpruned BP.
With carefully chosen pruning sets, even a branch that excludes the actual error can still return a degenerate substitute with the correct logical class.
Since the branches prune different sets of faults, those most likely to decode correctly vary from shot to shot.
Their complementary successes make WideBP far more accurate than unpruned BP.
Through this mechanism, WideBP turns degeneracy, a major obstacle to BP, into the diversity that parallel ensemble decoding requires.

We build the pruning sets offline from degenerate triples of faults, so that no branch loses the correct logical class.
All branches start together, and the ensemble stops as soon as $q$ branches converge or the iteration cap is reached.
It then returns the logical class that receives the most votes among the converged branches.
The latency of WideBP is thus set by the $q$-th branch to converge and bounded by the iteration cap of a single branch.
In the configurations of Table~\ref{tab:related}, this cap is $150$ iterations, whereas sequential decoders add up the iterations of their stages on the difficult shots, up to $36{,}080$ for Relay-BP and $640$ for Beam Search.

We write WideBP-$B$ for WideBP with $B$ branches, Relay-$R$ for Relay-BP with $R$ legs and Beam-$w$ for Beam Search with beam width $w$.
Figure~\ref{fig:intro}b compares them on the $[[144,12,12]]$ BB code under circuit-level noise at a physical error rate of $p=0.1\%$.
WideBP-300 reaches an LER per round of $2.2\times10^{-8}$, below Relay-601 ($3.9\times10^{-8}$) and Beam-64 ($5.1\times10^{-8}$), at a mean latency per round $29$-fold and $7$-fold shorter, respectively.
Notably, Relay-BP and Beam Search trade latency for accuracy, whereas WideBP becomes both more accurate and faster on average as $B$ increases.
The gains in accuracy and latency carry over to the $[[288,12,18]]$ BB\cite{Bravyi}, $[[450,32,8]]$ HP\cite{TillichZemor} and $[[472,122,16]]$ PP\cite{LeeUltra} codes.

The branches of WideBP are identical BP units that differ only in their pruning masks, which simplifies hardware implementation.
We implement an end-to-end $28$-nm ASIC design of WideBP, showing that the whole ensemble is feasible in practical hardware.
On the resulting ASIC decoder, WideBP-300 reaches an LER per round of $2.5\times10^{-8}$ at a mean latency of $0.24\,\mu$s per round, below the $1\,\mu$s error-correction cycle of superconducting processors.
WideBP thus combines high decoding accuracy with straightforward hardware implementation, offering a compelling approach to low-latency quantum decoding.

\section*{Results}
\subsection*{The decoding problem}
A Calderbank--Shor--Steane (CSS) code\cite{CalderbankShor,Steane} encodes $k$ logical qubits into $n$ physical qubits, and a syndrome-extraction circuit measures its $X$- and $Z$-type stabilizers in every round\cite{Fowler,Bravyi}.
A $Z$-memory (or $X$-memory) experiment of $N_{\mathrm r}$ rounds tests whether logical qubits prepared in the $Z$ (or $X$) basis are preserved.
Stim\cite{Stim} derives from the circuit a detector error model (DEM)\cite{DelfossePaetznick,Derks} with $N_d$ detectors and $N_f$ independent faults: fault $j$ occurs with prior probability $p_j$ and flips the detectors of column $j$ of the check matrix $H\in\mathbb F_2^{N_d\times N_f}$ and the logical observables of column $j$ of $O\in\mathbb F_2^{k\times N_f}$.
$XZ$ decoding uses only the detectors of the memory basis, on $H_{XZ}$, and $XYZ$ decoding those of both types, on $H_{XYZ}$.
Unless stated otherwise, we use $XZ$ decoding and write $H$ for $H_{XZ}$.

An error $\mathbf e\in\mathbb F_2^{N_f}$ is a set of faults and produces the syndrome $\mathbf s=H\mathbf e$; the actual error is the set of faults that occur in a shot.
From the prior probabilities and the syndrome of the actual error, BP estimates the posterior probability of each fault by passing messages on the decoding graph of $H$ and returns an estimate $\hat{\mathbf e}\in\mathbb F_2^{N_f}$.
BP converges once its estimate reproduces the syndrome, $H\hat{\mathbf e}=\mathbf s$.
We call $O\mathbf e$ the logical class of $\mathbf e$; the shot fails if $O\hat{\mathbf e}\neq O\mathbf e$.
The LER is the probability that a shot fails, and the latency is the time taken to decode it; unless stated otherwise, we report both per round, the latency of a shot divided by $N_{\mathrm r}$ and the LER as in Methods.

We describe each BP decoder by its parallelism $P$, the number of BP instances that can run at the same time, and its depth $D$, the number of BP iterations on the critical path of a shot (Table~\ref{tab:related}).
An iteration does not cost the same in every decoder: memory terms, normalizations and the size of the decoding graph change its number of operations.
To compare decoders on equal terms, we weigh each iteration by its cost $\eta$ relative to one plain min-sum iteration on $H$, which gives the normalized depth $\tilde D=\eta D$.

\subsection*{WideBP ensemble decoder}
Every branch of WideBP is min-sum BP\cite{Fossorier} with two standard modifications, a memory term\cite{KuoLai,EWAInit,RelayBP} and an iteration-dependent check-node normalization\cite{ChenFossorier,Roffe}.
WideBP runs $B$ such branches on the same syndrome (Algorithm~\ref{alg:decode}).
Branch $b$ has a precomputed pruning set $\mathcal U_b\subseteq\{1,\ldots,N_f\}$ and decodes with $H_b$, the check matrix $H$ without the columns of $\mathcal U_b$.
A pruned fault thus has no node in the decoding graph of $H_b$ and never enters the estimates of the branch.

\begin{algorithm}[t]\small
\caption{WideBP decoding}
\label{alg:decode}
\KwIn{syndrome $\mathbf s$, pruning sets $\mathcal U_1,\ldots,\mathcal U_B$, quorum $q$, iteration cap $T$}
Pruned check matrix $H_b\leftarrow H$ without the columns of $\mathcal U_b$; converged branches $\mathcal V\leftarrow\emptyset$\;
\For{$t=1$ \KwTo $T$}{
 \ForPar{every branch $b\notin\mathcal V$}{
  one BP iteration of branch $b$; estimate $\hat{\mathbf e}_b^{(t)}$\;
  \lIf{$H\hat{\mathbf e}_b^{(t)}=\mathbf s$}{$\hat{\mathbf e}_b\leftarrow\hat{\mathbf e}_b^{(t)}$, $\mathcal V\leftarrow\mathcal V\cup\{b\}$ \tcp*[f]{branch $b$ converges}}
 }
 \lIf{$|\mathcal V|\ge q$}{\textbf{break} \tcp*[f]{all branches stop}}
}
\eIf{$\mathcal V\ne\emptyset$}{
 \Return $\hat{\mathbf e}_{b^\star}$, the least-cost candidate of the most voted logical class \tcp*{Equation~\eqref{eq:select}}
}{
 \Return the $\hat{\mathbf e}_b^{(T)}$ with the fewest unsatisfied detectors\;
}
\end{algorithm}

The branches exchange no state.
At every iteration $t$, every running branch performs one update and forms its estimate $\hat{\mathbf e}_b^{(t)}$.
Branch $b$ converges at iteration $t_b$, with $H\hat{\mathbf e}_b^{(t_b)}=\mathbf s$; it then stops, takes this estimate as its candidate $\hat{\mathbf e}_b$ and joins the set $\mathcal V$ of converged branches.
WideBP collects candidates until $|\mathcal V|\ge q$, or for at most $T$ iterations, and then stops all remaining branches at once.
We call $q$ the quorum and use $q=5$ throughout.

Every candidate reproduces the syndrome, but candidates of different branches can differ in logical class.
WideBP therefore chooses its estimate from the logical class receiving the most votes,
\begin{equation}
\begin{gathered}
 \mathcal V^\star=\operatorname*{arg\,max}_{b\in\mathcal V}\bigl|\{b'\in\mathcal V:O\hat{\mathbf e}_{b'}=O\hat{\mathbf e}_b\}\bigr|,\\
 b^\star=\operatorname*{arg\,min}_{b\in\mathcal V^\star}\kappa(\hat{\mathbf e}_b),\qquad
 \hat{\mathbf e}=\hat{\mathbf e}_{b^\star}.
\end{gathered}
 \label{eq:select}
\end{equation}
The set $\mathcal V^\star$ holds the branches of every most-voted logical class, ties included.
Among them WideBP returns the candidate of least cost $\kappa(\mathbf e)=\sum_j e_j\Lambda_j$, which weights each fault by its prior log-likelihood ratio (LLR) $\Lambda_j=\ln[(1-p_j)/p_j]$, so that unlikely faults count more.
If no branch converges within $T$ iterations, $\mathcal V$ is empty, and WideBP returns the final estimate with the fewest unsatisfied detectors, $\hat{\mathbf e}_{\tilde b}^{(T)}$ with $\tilde b=\operatorname{arg\,min}_b|H\hat{\mathbf e}_b^{(T)}+\mathbf s|$, where $|\cdot|$ counts the nonzero entries.

Let $t^\star$ be the first iteration at which $|\mathcal V|\ge q$, and set $t_b=\infty$ for a branch that never converges and $t^\star=\infty$ if the quorum is never reached.
Since the pruning sets are fixed before decoding and the branches run in parallel, the parallelism $P$ and the depth $D$ of WideBP are
\begin{equation}
 P=B,\qquad D=\min\{T,t^\star\}\le T,
 \label{eq:cost}
\end{equation}
and its branches run $\sum_b\min\{t_b,D\}\le BD$ iterations on a shot, which set its operation count (Methods).

Since the branches differ only in their precomputed pruning masks, WideBP needs no adaptive trial generation, unlike BP-SF\cite{BPSF}, Beam Search\cite{BeamSearch} and Restart Belief\cite{RestartBelief}, whose syndrome flips or bit-fixing decisions depend on earlier decoding results.

\subsection*{Diversity from degeneracy}
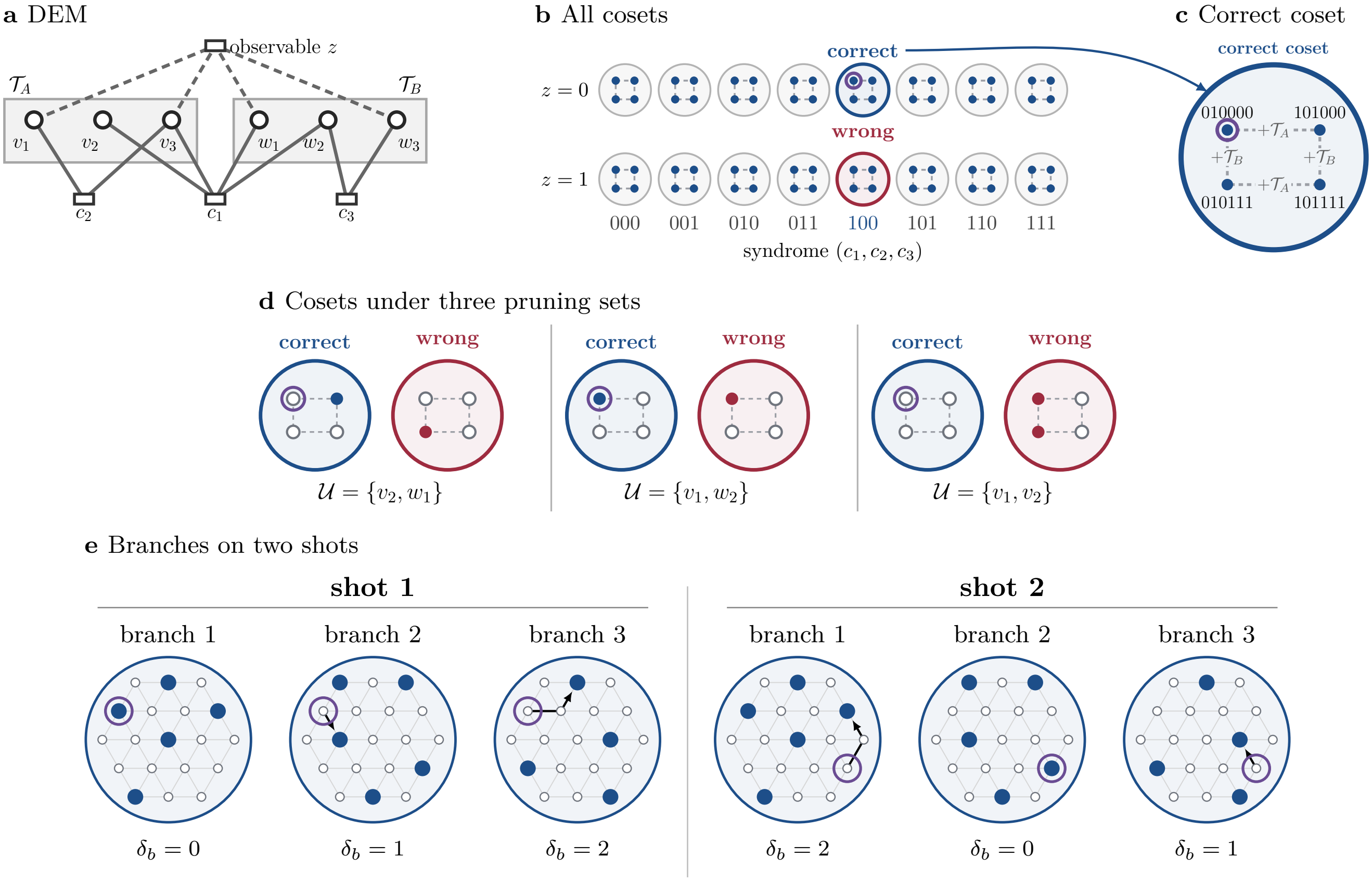
\begin{figure*}[t]
\centering
\subfloat[DEM\label{fig:toy:graph}]{\begin{tikzpicture}[scale=.53,transform shape]\wbToyGraph\end{tikzpicture}}\hfill
\subfloat[All cosets\label{fig:toy:all}]{\begin{tikzpicture}[remember picture,scale=.7,transform shape]\wbToyAll\end{tikzpicture}}\hfill
\subfloat[Correct coset\label{fig:toy:zoom}]{\makebox[2.5cm]{\begin{tikzpicture}[remember picture,scale=.56,transform shape]\wbToyZoom\end{tikzpicture}}}%
\begin{tikzpicture}[remember picture,overlay]\draw[wbflow,draw=wbInk] (wbcorrect.east) to[out=0,in=150] (wbzoom);\end{tikzpicture}\\[4pt]
\subfloat[Cosets under three pruning sets\label{fig:toy:sets}]{\begin{tikzpicture}[scale=.66,transform shape]\wbToyPrune\end{tikzpicture}}\\[4pt]
\subfloat[Branches on two shots\label{fig:toy:branches}]{\begin{tikzpicture}[font=\small]\wbBranches\end{tikzpicture}}
\caption{\textbf{Cosets and pruning sets.}
\textbf{a} A toy DEM of six faults, three detectors and one observable, with
two degenerate triples (shaded). \textbf{b} Its $2^6=64$ errors in $16$
cosets, by their syndrome and the value $z$ of the observable; for the actual
error $\{v_2\}$ (ring) and its syndrome $(1,0,0)$, the correct ($z=0$) and the
wrong coset ($z=1$) are outlined. \textbf{c} The correct coset enlarged;
dashed edges join errors that differ by one triple. \textbf{d} The two
cosets of syndrome $(1,0,0)$ under three pruning sets $\mathcal U$, with the errors
that the set keeps filled, those it excludes open and the actual error
ringed: different sets keep different errors. \textbf{e} Schematic for a large
code: the correct coset on two shots under three branches. On each
shot, one branch keeps the actual error and has coset distance $\delta_b=0$;
the other branches exclude it but keep a substitute error $\delta_b>0$
triples away (arrow).}
\label{fig:toy}
\end{figure*}

Since a pruned fault never enters the estimates of its branch, WideBP must prune systematically.
To this end, we first consider the coset of an error $\mathbf e$,
\begin{equation}
 \mathcal C_{\mathbf e}=\bigl\{\widetilde{\mathbf e}\in\mathbb F_2^{N_f}:
 H\widetilde{\mathbf e}=H\mathbf e,\ O\widetilde{\mathbf e}=O\mathbf e\bigr\},
 \label{eq:coset}
\end{equation}
the errors with the same syndrome and the same logical class as $\mathbf e$.
Distinct errors with the same syndrome and logical class are degenerate, and the decoder succeeds with any of them.
A coset thus holds an error together with all errors degenerate with it, and the cosets partition the errors.
Figure~\ref{fig:toy} shows the cosets of a toy DEM with six faults, three detectors and one observable (Fig.~\ref{fig:toy}a), in which we write an error as the set of its faults, such as $\{j\}$ for the error with $e_j=1$ alone.
Its $64$ errors fall into $16$ cosets of four (Fig.~\ref{fig:toy}b).
For the actual error $\{v_2\}$, the decoder succeeds with any of the four errors of the correct coset (Fig.~\ref{fig:toy}c) and fails with any error of the wrong coset, which has the same syndrome but the other logical class.

The simplest source of degeneracy in a DEM is a degenerate triple, a set $\mathcal T=\{j,u,v\}$ of three faults whose columns of $A=[H;O]$ sum to zero,
\begin{equation}
 \mathbf a_j+\mathbf a_u+\mathbf a_v=\mathbf0,
 \label{eq:triple}
\end{equation}
and we write $\mathfrak T$ for the set of all triples of $A$, which we find once per DEM (Methods).
Adding the indicator vector $\ind_{\mathcal T}$ of a triple to an error changes neither its syndrome nor its logical class, so the errors $\{j\}$ and $\{u,v\}$ are degenerate.
The toy DEM has two triples, $\mathcal T_A=\{v_1,v_2,v_3\}$ and $\mathcal T_B=\{w_1,w_2,w_3\}$ (Fig.~\ref{fig:toy}a, shaded), and the four errors of each of its cosets differ from one another by triples (Fig.~\ref{fig:toy}c, dashed edges).

As possible estimates, a branch excludes every error that contains one of its pruned faults and still keeps all the others.
In the toy DEM, pruning one fault of each triple, $\mathcal U=\{v_2,w_1\}$, excludes the actual error but keeps the degenerate error $\{v_1,v_3\}$ in the correct coset (Fig.~\ref{fig:toy}d, left), whereas $\mathcal U=\{v_1,w_2\}$ keeps the actual error itself (middle): each set keeps one of the four errors of every coset, but which one depends on the set.
Pruning two faults of one triple, $\mathcal U=\{v_1,v_2\}$, excludes every error of the correct coset but keeps two of the wrong coset (right): the branch loses the correct logical class, and every candidate it can return fails the shot.

WideBP therefore prunes at most one fault per triple:
\begin{equation}
 |\mathcal T\cap\mathcal U_b|\le1\qquad\text{for every triple }\mathcal T.
 \label{eq:onerule}
\end{equation}
Under this rule no coset is emptied (Proposition~\ref{prop:span}), and a branch keeps the same fraction $2^{-|\mathcal U_b|}$ of the errors of every coset (Proposition~\ref{prop:count}).
Every pruned fault $j$ can also be replaced: for each triple $\{j,u,v\}$ through $j$, the pair $\{u,v\}$ remains in $H_b$, so an error that contains $j$ has a degenerate substitute error with $j$ removed and $u$ and $v$ toggled.
Different pruning sets that obey this rule thus give the branches different BP decoding problems, none of which loses the correct logical class.

Algorithm~\ref{alg:sets} constructs the sets branch by branch, from $\mathcal U_1$ to $\mathcal U_B$.
\begin{algorithm}[t]\small
\caption{Pruning-set construction}
\label{alg:sets}
\KwIn{triples $\mathfrak T$, prior probabilities $p_j$, width $B$}
\For{$b=1$ \KwTo $B$}{
 $c_j\leftarrow|\{b'<b:j\in\mathcal U_{b'}\}|$ for every fault $j$ \tcp*{pruning count, $0$ for $b=1$}
 $\mathcal U_b\leftarrow\emptyset$\;
 \ForEach{$\mathcal T\in\mathfrak T$ in increasing order of $c(\mathcal T)=\sum_{j\in\mathcal T}c_j$, ties at random}{
  $\mathcal M\leftarrow\mathcal M_b(\mathcal T)$ \tcp*{eligible faults, equation~\eqref{eq:member}}
  \eIf{$\mathcal M\ne\emptyset$}{
   $j^\star\leftarrow\operatorname*{arg\,min}_{j\in\mathcal M}p_j$, ties to the smallest $c_j$ \tcp*{prune least probable fault}
   $\mathcal U_b\leftarrow\mathcal U_b\cup\{j^\star\}$\;
  }{no member of $\mathcal T$ is pruned\;}
 }
}
\KwOut{$\mathcal U_1,\ldots,\mathcal U_B$}
\end{algorithm}%
Starting from an empty set, branch $b$ visits the triples and adds a fault to $\mathcal U_b$ whenever at least one member of the current triple is eligible, that is, belongs to
\begin{equation}
\begin{split}
 \mathcal M_b(\mathcal T)=\bigl\{j\in\mathcal T:\ &|\mathcal T'\cap(\mathcal U_b\cup\{j\})|\le1\\
 &\text{for every triple}\ \mathcal T'\bigr\}.
\end{split}
 \label{eq:member}
\end{equation}
The final set is thus maximal under the rule (Proposition~\ref{prop:maximal}).
Algorithm~\ref{alg:sets} visits the triples in increasing order of $c(\mathcal T)=\sum_{j\in\mathcal T}c_j$, where the pruning count $c_j$ is the number of earlier sets that contain fault $j$, so that the faults are pruned by nearly equal numbers of branches and the sets overlap little (Proposition~\ref{prop:overlap}).
From each visited triple, it prunes the least probable eligible member, minimizing the probability that this selected fault occurs in the actual error.
In the $Z$-memory experiment of the $[[144,12,12]]$ BB code, the $N_f=8{,}784$ faults form $|\mathfrak T|=8{,}640$ triples, and with $B=75$ each branch prunes $31\%$ to $36\%$ of the faults and $31\%$ to $39\%$ of the edges.

The pruning set decides which errors of the correct coset a branch keeps.
For branch $b$, we define the coset distance $\delta_b$ as the number of pruned faults in the actual error.
Flipping one triple through each of these faults removes it and gives a substitute error that the branch keeps, $\delta_b$ triples away from the actual error (Fig.~\ref{fig:toy}e, where neighbouring errors differ by one triple).
A branch with $\delta_b=0$ keeps the actual error.
Every other branch also keeps the correct logical class, but to correct the shot it must find a degenerate error at least $\delta_b$ triple flips away from the actual error.
This becomes harder as $\delta_b$ grows, so branches of smaller coset distance are more likely to correct a shot.
Since the branches prune different faults, a wider ensemble is more likely to contain a branch of small coset distance for a given shot.

\subsection*{Complementary branches}
\begin{figure*}[t]
\centering
\subfloat[Single branches\label{fig:acc}]{\includegraphics[width=.31\textwidth]{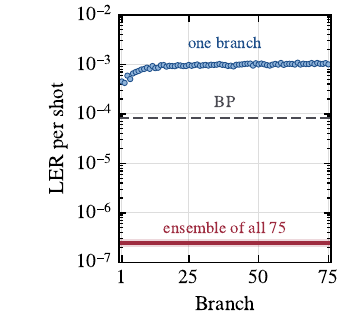}}\hfill
\subfloat[Coset distance\label{fig:dist}]{\includegraphics[width=.35\textwidth]{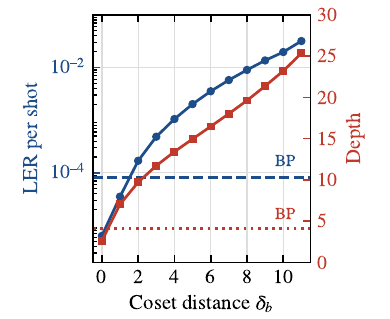}}\hfill
\subfloat[Width\label{fig:width}]{\includegraphics[width=.31\textwidth]{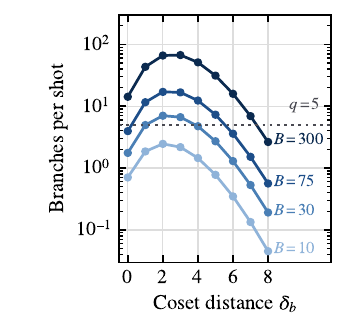}}
\caption{\textbf{Complementary branches.} The branches of WideBP on the
$[[144,12,12]]$ BB code, $Z$-memory experiment, $p=0.1\%$; each branch also decodes the
same shots alone. \textbf{a} LER per shot
of each branch of WideBP-75 alone (dots), of BP (dashed line) and of the ensemble (solid
line). \textbf{b} LER per shot (circles, left axis) and mean depth in iterations to converge (squares, right axis) of a branch of WideBP-75 against its coset distance $\delta_b$ on the shot, and of BP, which prunes nothing (dashed and dotted lines). \textbf{c} Mean number of branches per shot at each coset distance in WideBP-$B$ for $B=10$, $30$, $75$ and $300$; the dotted line marks the quorum $q=5$.}
\label{fig:diversity}
\end{figure*}

Figure~\ref{fig:diversity}a shows the LER of each branch of WideBP-75 and of the ensemble on the $[[144,12,12]]$ BB code at $p=0.1\%$.
Because of its pruned faults, a single branch is less accurate than BP, with an LER about ten times higher: when it prunes faults of the actual error, it must find a substitute error instead, which is generally heavier (Methods).
The ensemble, however, reaches an LER more than two orders of magnitude below that of BP, as the branches complement each other: every shot is corrected by at least one branch alone.

Figure~\ref{fig:diversity}b shows the LER of the branches along another axis, the coset distance instead of the branch, together with their depth.
For every pair of shot and branch, we compute $\delta_b$ from the sampled actual error, and over the pairs of equal $\delta_b$ we obtain the LER and the mean depth, the number of iterations until the branch converges.
Branches of smaller $\delta_b$ have a lower LER and a smaller depth.
In particular, a branch with $\delta_b=0$ keeps the actual error but excludes some of its degenerate errors, so that its beliefs are split among fewer errors than those of BP; it is therefore more accurate than BP and converges sooner.

Since the actual error varies from shot to shot, the branches of small coset distance also differ between shots.
Figure~\ref{fig:diversity}c shows the mean number of branches per shot at each coset distance; this number grows with $B$ at every $\delta_b$, and for $\delta_b=0$ it rises from $0.71$ at $B=10$ to $14.2$ at $B=300$.
In WideBP-75, $78\%$ of the shots have at least one branch with $\delta_b=0$.
As the quorum consists of the first $q$ branches to converge, and branches of smaller $\delta_b$ converge in fewer iterations, these branches are more likely to vote, so a wider ensemble fills the quorum sooner and with more accurate branches.
Branches of larger $\delta_b$ seldom alter the vote: their LER stays below $1\%$ up to $\delta_b=8$ (Fig.~\ref{fig:diversity}b), so most of them still converge to a substitute error in the correct logical class, and a branch that does not converge returns no candidate and does not vote.
The accuracy of WideBP therefore improves with $B$, as the vote on each shot is increasingly determined by the branches of smallest coset distance.

\subsection*{Accuracy and latency on the $[[144,12,12]]$ BB code}
We evaluate on the $[[144,12,12]]$ BB code in $X$- and $Z$-memory experiments of $12$ rounds, with WideBP-$B$ for $B=10$ to $300$ branches, $q=5$ and $T=150$.
The comparison decoders run in the settings of their papers (Methods): BP, BP-OSD with combination-sweep OSD of order $10$ (CS-10), BP-SF, AutDEC, Beam Search with beam widths $8$, $32$ and $64$, and Relay-BP with $R=601$ and $R=301$ legs in the two settings of its paper\cite{RelayBP}.

Table~\ref{tab:compare} lists every decoder at $p=0.1\%$, and WideBP also on the ASIC decoder described below (Real-time decoding in hardware).
BP-SF
\begin{table*}[t]
\caption{\textbf{Decoders on the $[[144,12,12]]$ BB code at $p=0.1\%$.}
The decoders are compared by LER per round, latency per round, normalized
depth per shot and operations per shot, on one AMD EPYC 7763 CPU and, for
WideBP, also on the ASIC decoder. Against Relay-601 and
Beam-64, which have a similar worst-case operation count, WideBP-300 is more
accurate, with a mean latency 29-fold and 7-fold shorter, a
$99.99$th-percentile latency 39-fold and 14-fold shorter and a worst-case
latency 464-fold and 884-fold shorter.}
\label{tab:compare}
\centering\footnotesize\setlength{\tabcolsep}{2.8pt}
\begin{tabular}{ll cccc@{\hspace{4pt}}cc@{\hspace{4pt}}cc@{\hspace{8pt}}cccc}
\toprule
 & & \multicolumn{8}{c}{CPU} & \multicolumn{4}{c}{ASIC decoder} \\
\cmidrule(lr){3-10}\cmidrule(lr){11-14}
 & & LER & \multicolumn{3}{c}{latency (ms)} & \multicolumn{2}{c}{norm.\ depth} & \multicolumn{2}{c}{operations ($10^{7}$)} & LER & \multicolumn{3}{c}{latency ($\mu$s)} \\
\cmidrule(lr){4-6}\cmidrule(lr){7-8}\cmidrule(lr){9-10}\cmidrule(lr){12-14}
decoder & configuration & ($10^{-8}$) & mean & 99.99\% & worst & mean & worst & mean & worst & ($10^{-8}$) & mean & 99.99\% & worst \\
\midrule
BP & $T=150$ & 1{,}304 & 0.071 & 2.08 & 2.57 & 4.7 & 169 & 0.10 & 3.70 & --- & --- & --- & --- \\
BP-OSD & CS-10 & 23.6 & 0.65 & 718 & 1{,}176 & --- & --- & 0.40 & 1{,}303 & --- & --- & --- & --- \\
BP-SF$^{a}$ & 100 trials & 27.7 & --- & --- & --- & 7.7 & 202 & 0.18 & 223 & --- & --- & --- & --- \\
AutDEC & 72 branches & 657 & --- & --- & --- & 15.0 & 10{,}086 & 20.1 & 15{,}863 & --- & --- & --- & --- \\
\midrule
Beam$^{a}$ & $w=32$ & 7.24 & 0.34 & 5.53 & 655 & 10.2 & 354 & 0.22 & 262 & --- & --- & --- & --- \\
Beam$^{a}$ & $w=64$ & 5.14 & 0.34 & 5.51 & 2{,}606 & 10.3 & 666 & 0.23 & 1{,}312 & --- & --- & --- & --- \\
\midrule
Relay & $R{=}301$ & 8.83 & 0.24 & 5.48 & 653 & 7.5 & 20{,}261 & 0.16 & 443 & --- & --- & --- & --- \\
Relay & $R{=}601$ & 3.86 & 1.40 & 15.8 & 1{,}369 & 41.5 & 40{,}432 & 0.91 & 883 & --- & --- & --- & --- \\
\midrule
WideBP & $B=20$ & 12.8 & 0.083 & 0.44 & 2.60 & 3.7 & 116 & 1.61 & 50.7 & 10.7 & 0.33 & 1.41 & 23.6 \\
WideBP & $B=50$ & 5.37 & 0.065 & 0.41 & 2.75 & 2.7 & 117 & 2.99 & 128 & 4.88 & 0.28 & 0.87 & 23.6 \\
WideBP & $B=75$ & 3.98 & 0.059 & 0.41 & 2.80 & 2.5 & 118 & 4.04 & 193 & 3.73 & 0.27 & 0.75 & 23.6 \\
WideBP & $B=150$ & 2.73 & 0.051 & 0.39 & 2.86 & 2.1 & 118 & 6.96 & 387 & 2.75 & 0.25 & 0.66 & 23.6 \\
WideBP & $B=300$ & 2.24 & 0.048 & 0.40 & 2.95 & 1.9 & 118 & 12.6 & 775 & 2.46 & 0.24 & 0.58 & 23.6 \\
\bottomrule
\end{tabular}

\smallskip\raggedright $^{a}$\,Depth is the critical path, as if the trials
of BP-SF and the paths of Beam Search ran in parallel.
\end{table*}%
and AutDEC are less accurate than BP-OSD, whereas Beam Search, Relay-BP and WideBP are more accurate.
Figure~\ref{fig:intro}b compares the
\begin{figure*}[t]
\centering
\subfloat[Accuracy\label{fig:ler:p}]{\includegraphics[width=.48\textwidth]{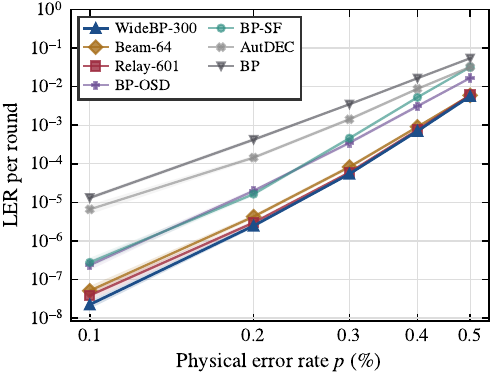}}\hfill
\subfloat[Latency distribution\label{fig:ler:dist}]{\includegraphics[width=.48\textwidth]{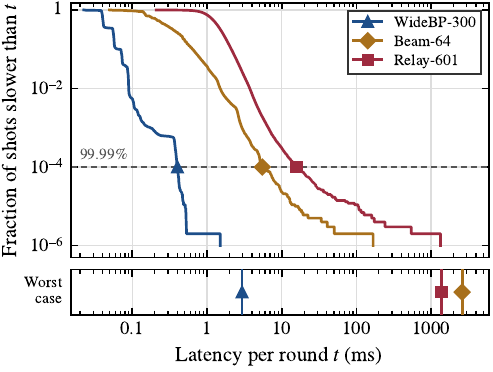}}
\caption{\textbf{Accuracy and latency on the $[[144,12,12]]$ BB code.}
\textbf{a} LER per round against the physical error rate $p$: WideBP-300, Beam-64, Relay-601, BP-OSD, BP-SF, AutDEC
and BP. \textbf{b} Fraction of the shots whose latency per round exceeds $t$, at
$p=0.1\%$, over $10^6$ timed shots: WideBP-300, Beam-64 and Relay-601. The
marker on each
curve is its $99.99$th percentile (dashed line), and the lower panel marks the
worst cases.}
\label{fig:ler}
\end{figure*}%
three over their configurations.
WideBP-300 reaches the lowest LER of all decoders, below Relay-601.
WideBP-75 is about as accurate as Relay-601 and WideBP-50 as Beam-64, and WideBP-20 is already more accurate than BP-OSD.
We take WideBP-300 as the representative configuration, since in the worst case its $300$ branches run about as many operations as Relay-601 (Table~\ref{tab:compare}).
Over $p=0.1\%$ to $0.5\%$, its LER lies below those of all the other decoders at every $p$ (Fig.~\ref{fig:ler}a).

We timed every decoder at $p=0.1\%$ on one AMD EPYC 7763 CPU with $64$ cores at its base clock, each comparison decoder in its released implementation on one core and WideBP with one core per branch (Methods).
Figure~\ref{fig:intro}b shows the three decoders and BP-OSD from their mean to their worst-case latency.
The comparison decoders gain accuracy at the cost of latency: Relay-601 is $2.3$-fold more accurate than Relay-301 but $6$-fold slower on average, and the mean latency of Beam Search stays nearly constant while its worst case grows with its beam width.
The latency of WideBP instead falls as its accuracy rises: from $B=10$ to $300$, its LER falls $15$-fold and its mean latency more than halves, because a wider ensemble holds more branches that converge early and fills its quorum sooner, and on every shot an added branch cannot raise the depth (Proposition~\ref{prop:depth}).
WideBP-300 decodes a round in $0.048$\,ms on average, below the millisecond round of trapped ions and neutral atoms, $29$-fold and $7$-fold faster than Relay-601 and Beam-64.
The whole distribution of the latency shows the same (Fig.~\ref{fig:ler}b): $99.99\%$ of the shots of WideBP-300 take at most $0.40$\,ms per round, $39$-fold and $14$-fold less than for Relay-601 and Beam-64.
In the worst case, WideBP stops after $T=150$ iterations, $3.0$\,ms per round for WideBP-300, whereas Relay-601 may run $36{,}080$ iterations and Beam-64 runs its paths one after another in its released code, so that their worst cases are $464$-fold and $884$-fold longer.

\begin{figure*}[t]
\centering
\subfloat[Architecture\label{fig:hw:arch}]{\includegraphics[scale=1,trim=0 12.4pt 191.9pt 0,clip]{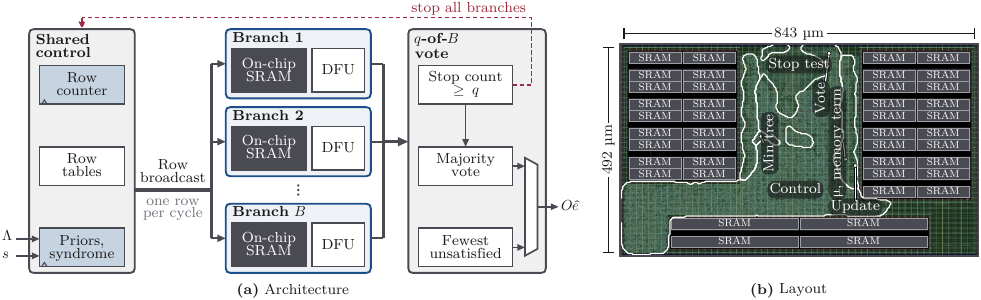}}\hfill
\subfloat[Layout\label{fig:hw:layout}]{\includegraphics[scale=1,trim=288.2pt 12.4pt 0 0,clip]{figures/fig4_hw.pdf}}
\caption{\textbf{WideBP in a $28$-nm ASIC design.} \textbf{a} Architecture: a
shared control broadcasts one detector row per clock cycle to $B$ branches;
the branches are identical circuits that differ only in the pruning
mask loaded at power-up.
Each branch stores the marginal LLRs of the faults and the messages of the
detectors in on-chip SRAM and updates them in a DFU, and a $q$-of-$B$ vote stops the branches and returns the logical
class $O\hat{\mathbf e}$.
\textbf{b} Layout of one branch with the control and the vote,
$843\times492\,\mu$m.
WideBP-$B$ repeats only the branch, and its $B$ branches share one control and one vote.}
\label{fig:hw}
\end{figure*}%
Latency, however, depends on the implementation and the CPU.
The normalized depth $\tilde D$ is a property of the algorithm and compares the decoders on equal terms, with the same result: the mean normalized depth of WideBP-300 is $22$-fold smaller than that of Relay-601 and $5.4$-fold smaller than that of Beam-64, even with the paths of Beam Search counted as running in parallel (Table~\ref{tab:compare}).
In the worst case, the normalized depth of WideBP-300 is $118$, set by its cap, against $40{,}432$ for Relay-601, a $342$-fold larger value, and $666$ for Beam-64.
Supplementary Fig.~3 shows the normalized depth of every configuration and its distribution.

A real-time decoder has a fixed time for each shot, and a shot whose decoding has not finished by then counts as a failure.
Under such a budget, the difference in depth becomes a difference in accuracy.
With a budget of $150$ iterations per shot, WideBP-300 already reaches its final LER, $5.5\times10^{-5}$, whereas Beam-64 and Relay-601 are still at $2.1\times10^{-3}$ and $3.1\times10^{-2}$, $25$-fold and $520$-fold above their final LER (Supplementary Fig.~4, $p=0.3\%$).

The low latency of WideBP comes at the cost of more operations.
The comparison decoders run their later stages only on the shots that their first stage fails, whereas every branch of WideBP runs on every shot until it converges or the ensemble stops.
At $p=0.1\%$, WideBP-300 thus executes on average $14$-fold more operations than Relay-601 and $55$-fold more than Beam-64 (Table~\ref{tab:compare}).
In QEC, however, the operation count is secondary to accuracy and latency.
The decoder must keep pace with the rounds, and the operations of WideBP can run in parallel on classical hardware, one unit per branch, without adding to the latency.
In the worst case, moreover, WideBP-300 executes no more operations than the others, $7.8\times10^9$ against $8.8\times10^9$ for Relay-601 and $1.3\times10^{10}$ for Beam-64 (Table~\ref{tab:compare}, Supplementary Fig.~5).

\subsection*{Real-time decoding in hardware}
The structure of WideBP makes it simple to build in hardware.
We designed WideBP as a $28$-nm ASIC decoder that performs the decoding end to end, from the syndrome to the logical class (Fig.~\ref{fig:hw}a).
A shared control broadcasts each detector row to $B$ branches, each with its own on-chip SRAM and a pipelined decoding functional unit (DFU), and a $q$-of-$B$ vote stops the branches and returns the logical class.
Each branch updates one row per clock cycle.
Pruning is implemented as a mask loaded at power-up, so that the branches are copies of one block that differ only in this mask.
As the branches exchange no state, each is connected only to the control and the vote, and these parts, shared by all branches, add little to the area of the ensemble ($4.8\%$ of the area of WideBP-300).
The layout of one branch with the control and the vote (Fig.~\ref{fig:hw}b) runs at $500$\,MHz with a $1.0$\,V supply (Methods).

Table~\ref{tab:compare} reports the LER and the latency per round of the ASIC decoder at $p=0.1\%$.
The ASIC decoder shows the behaviour measured on the CPU: a wider ensemble is both more accurate and faster.
From $B=10$ to $300$, the LER per round decreases $12$-fold, from $2.86\times10^{-7}$ to $2.46\times10^{-8}$, the mean latency per round from $0.40$ to $0.24\,\mu$s and its $99.99$th percentile from $3.77$ to $0.58\,\mu$s, while the worst case remains $23.6\,\mu$s per round for every $B$, as it is set by the iteration cap.
WideBP-50 already completes $99.99\%$ of its shots within $0.87\,\mu$s per round, and WideBP-300 within $0.58\,\mu$s, below the microsecond round of superconducting processors (Fig.~\ref{fig:intro}b, Supplementary Fig.~6).

\subsection*{Validation on other codes}
\begin{figure*}[t] 
\centering
\subfloat[{$[[288,12,18]]$ BB}\label{fig:codes:288}]{\includegraphics[width=.32\textwidth]{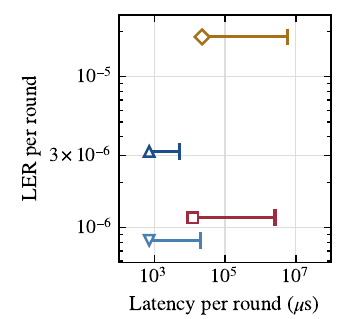}}\hfill
\subfloat[{$[[450,32,8]]$ HP}\label{fig:codes:450}]{\includegraphics[width=.32\textwidth]{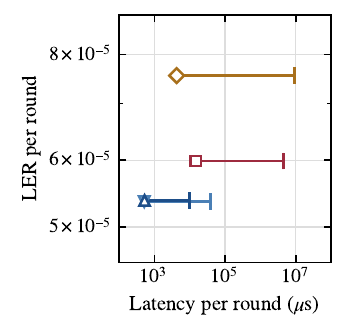}}\hfill
\subfloat[{$[[472,122,16]]$ PP}\label{fig:codes:472}]{\includegraphics[width=.32\textwidth]{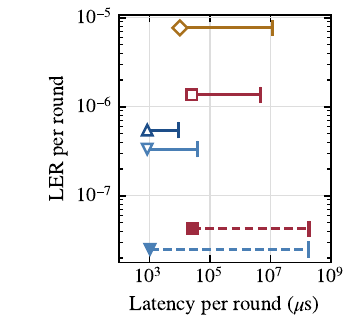}}\\[-2pt]
\includegraphics{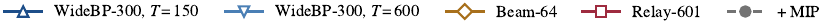}
\caption{\textbf{Accuracy and latency on other codes.} LER per round against
the latency per round on the CPU, each decoder from its mean (open
marker) to its worst case (bar), on \textbf{a} the $[[288,12,18]]$ BB code at
$p=0.35\%$, \textbf{b} the $[[450,32,8]]$ HP code
at $p=0.15\%$ and \textbf{c} the $[[472,122,16]]$ PP code at
$p=0.15\%$; WideBP-300 at $T=150$ and $T=600$,
Beam-64 and Relay-601. In \textbf{c}, WideBP-300 ($T=600$) and Relay-601 are
also shown with a second stage by MIP (filled markers, dashed lines).}
\label{fig:codes}
\end{figure*}

WideBP-300 runs on three further codes: the $[[288,12,18]]$ BB code, the $[[450,32,8]]$ HP code and the $[[472,122,16]]$ PP code\cite{LeeUltra} (Methods).
On all three codes, it uses the settings of the $[[144,12,12]]$ BB code, except for the memory strength and the size of the pruning sets on the HP code, and is shown with $T=150$ and with $T=600$ (Fig.~\ref{fig:codes}).
On the HP and PP codes,
WideBP-300 is more accurate than Relay-601 and Beam-64 already at $T=150$.
On the $[[288,12,18]]$ BB code it is more accurate than Beam-64, but it needs $T=600$ to fall below Relay-601.
On the BB and PP codes, which have larger code distances, nearly all the remaining failures occur because no branch converges within $T$, so increasing $T$ corrects many of these shots.
On the HP code, of distance $8$, the failures arise from converged estimates in the wrong logical class, so increasing $T$ to $600$ leaves the LER unchanged.
The latency, measured as on the $[[144,12,12]]$ BB code, retains its advantage on all three codes.
The mean latency of WideBP-300 is $8$-fold to $31$-fold shorter than that of Beam-64 and $17$-fold to $30$-fold shorter than that of Relay-601, and its worst case stays at milliseconds, against seconds for Beam Search and Relay-BP.

The shots that a BP-based decoder leaves unconverged can be passed to a slower second stage that approximates the most likely error, as in the hierarchical decoders for high-rate codes\cite{ZhaoUHR,Mitten}.
We add a second stage based on mixed-integer programming (MIP) to both decoders on the $[[472,122,16]]$ PP code at $p=0.15\%$. If no branch of WideBP converges within $T$, or no leg of Relay-601 converges, MIP searches for the most likely error consistent with the syndrome\cite{Cain}.
The second stage reduces the LER of both decoders by about an order of magnitude.
WideBP retains a lower LER and decodes in less than one-tenth the time required by Relay-BP on average (Fig.~\ref{fig:codes}c).
WideBP is thus also suited as the first stage of a multi-stage decoder\cite{DelfosseHier,SmithPredecoder}.

\subsection*{Comparison with GARI}
GARI is the ensemble decoder closest to WideBP: it runs $M$ BP branches in parallel, each updating the detectors with the layered schedule in its own random order redrawn every iteration\cite{GARI}.
The decoders compared above run flooding, so we compare GARI separately with WideBP under both layered and flooding schedules.
GARI also decodes on a different check matrix.
On the $Z$ memory of the $[[144,12,12]]$ BB code, the decoders compared above use $XZ$ decoding, on $H_{XZ}$ ($936\times8{,}784$).
GARI uses $XYZ$ decoding and extends $H_{XYZ}$ ($1{,}728\times67{,}752$) by $16{,}704$ auxiliary faults and as many constraint rows, to $H_{\mathrm{GARI}}$ ($18{,}432\times84{,}456$).
For this comparison, WideBP decodes on $H_{XYZ}$, without the auxiliary faults and constraint rows of GARI.

\begin{figure*}[t]
\centering
\subfloat[Layered\label{fig:gari:layered}]{\includegraphics[width=.32\textwidth]{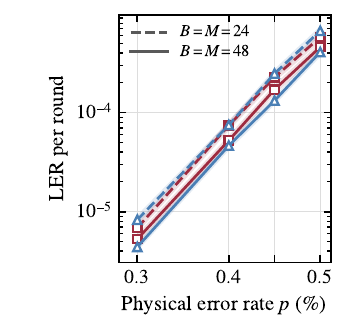}}\hfill
\subfloat[Flooding\label{fig:gari:flooding}]{\includegraphics[width=.32\textwidth]{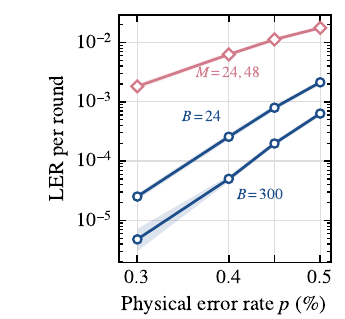}}\hfill
\subfloat[Clock cycles\label{fig:gari:cycles}]{\includegraphics[width=.32\textwidth]{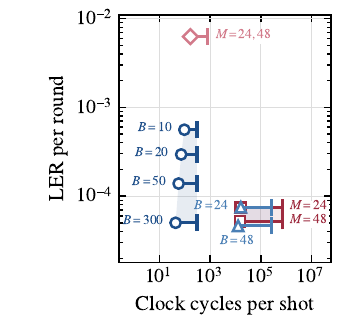}}\\[-2pt]
\includegraphics{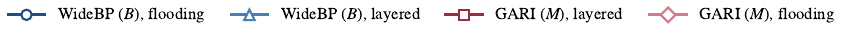}
\caption{\textbf{Comparison with GARI.} $[[144,12,12]]$ BB code, $Z$-memory experiment,
$XYZ$ decoding; GARI-$M$\cite{GARI} is the ensemble of $M$ layered decoders,
run as released; layered WideBP updates its detector rows in the random order
of GARI. \textbf{a} Layered schedule: LER per round against $p$ at
$B=M=24$ (dashed) and $48$ (solid). \textbf{b} Flooding: LER per
round against $p$. The branches of GARI coincide, so GARI of any $M$ gives the
same result, whereas WideBP retains its diversity. \textbf{c} LER per round
against the latency per shot in clock cycles at $p=0.4\%$, with a hardware
unit for every branch, from the mean (open marker) to the worst
case (bar).}
\label{fig:gari}
\end{figure*}

Figure~\ref{fig:gari}a compares GARI with layered WideBP, which updates its detector rows in the random order of GARI, redrawn every iteration.
On the smaller $H_{XYZ}$, without the auxiliary faults and constraint rows of GARI, layered WideBP is about as accurate as GARI at the same width.
Figure~\ref{fig:gari}b compares the two under flooding, which updates every detector and every fault at once.
GARI then loses its diversity: its branches, which differ only in their update order, become identical, and GARI of any $M$ is only as accurate as a single branch.
WideBP retains the diversity of its pruning sets, and flooding WideBP-300 is more than an order of magnitude more accurate than GARI at every $p$.

Figure~\ref{fig:gari}c compares the latency at $p=0.4\%$ in clock cycles, with a hardware unit for every branch.
The layered schedule updates one detector row per clock cycle so that an iteration takes as many cycles as there are detectors, $1{,}728$ for WideBP.
$H_{\mathrm{GARI}}$ has $18{,}432$ rows, but the FPGA decoder of GARI updates only the $1{,}728$ detector rows one per cycle and its $16{,}704$ constraint rows in parallel, overlapped with them\cite{GARIFPGA}.
We count GARI in the same way, $1{,}728$ cycles per iteration and $10$ more to fill its pipeline.
Flooding takes two clock cycles per iteration given enough hardware\cite{Maurer}.
Layered WideBP runs about as many iterations as GARI on average, about nine at width $24$, and its worst case is $2.6$-fold shorter, bounded by an iteration cap of $150$ against the $400$ of GARI.
Flooding WideBP-300 achieves a lower LER than layered GARI-24 while taking only $43$ clock cycles on average and $300$ at most.
WideBP thus benefits from its ensemble under either schedule, and with flooding it is an accurate decoder that runs fully in parallel, across its branches as well as within each iteration.

\section*{Discussion}
We have presented WideBP, a parallel ensemble decoder whose BP branches each decode on a graph pruned by a different set of faults.
For real-time decoding, WideBP offers three advantages:
\begin{itemize}
\item \emph{Accuracy and latency together.} Sequential decoders gain accuracy by running more stages one after another, which lengthens their latency on the difficult shots.
WideBP instead gains accuracy by running more branches in parallel, and an added branch never raises the depth of a shot (Proposition~\ref{prop:depth}), so that its accuracy comes at no cost in latency (Fig.~\ref{fig:intro}b).
Its worst case, bounded by the iteration cap of a single branch, is more than two orders of magnitude shorter than those of the sequential decoders (Table~\ref{tab:compare}), which is of practical importance for real-time decoding.
\item \emph{Generality.} The pruning sets are built from the degenerate triples of the DEM alone and need neither code automorphisms nor a particular update schedule.
The construction thus carries over unchanged to the DEM with the detectors of both types and to the HP and PP codes (Fig.~\ref{fig:codes}, Supplementary Fig.~1); WideBP benefits from its ensemble under flooding as well as under the layered schedule (Fig.~\ref{fig:gari}); and it can serve as the fast first stage of a multi-stage decoder (Fig.~\ref{fig:codes}c).
\item \emph{Hardware simplicity.} Pruning is simple to implement in hardware, as a mask loaded at power-up into otherwise identical branches, and it moreover removes about a third of the faults and edges from the decoding graph of each branch, which reduces its operations.
Each branch applies the standard BP update rule, for which established hardware architectures exist\cite{Hocevar,Valls,Maurer}, and since the branches exchange no information, the ensemble needs only a simple control logic.
Our ASIC decoder therefore implements not only a single branch but the whole ensemble, including the vote, and decodes a round in $0.24\,\mu$s on average (Fig.~\ref{fig:hw}).
\end{itemize}

The advantages of WideBP rest on the diversity of its branches.
Each branch alone is less accurate than BP, yet the ensemble is far more accurate than BP because each branch follows its own trajectory on its own pruned graph and fails on different shots.
The ensemble draws this diversity from degeneracy, which plays three roles:
\begin{itemize}
\item \emph{Keeping the actual error.} A branch that keeps the actual error but excludes some of its degenerate errors splits the beliefs of BP among fewer errors and therefore decodes more accurately than BP on the same shots (Fig.~\ref{fig:diversity}c).
\item \emph{Excluding the actual error.} Under the rule of equation~\eqref{eq:onerule}, every pruned fault can be replaced by two faults that remain, so a branch that excludes the actual error still keeps a substitute error and rarely converges to the wrong logical class.
Without the rule, pruning is harmful (Supplementary Table~2).
\item \emph{Trading degeneracy for diversity.} Each branch excludes some degenerate errors and thus gives up part of the degeneracy. Since the branches exclude different degenerate errors, the coset distance of each branch varies from shot to shot, and so do the branches most likely to correct the shot; this variation is the diversity of the ensemble (Fig.~\ref{fig:toy}e).
\end{itemize}

WideBP trades operations for latency: the width that shortens its latency also increases its operations and hardware.
Although latency is the more critical metric in real-time QEC, reducing the operations remains an objective of future work, for instance through pruning sets that reach the same accuracy with fewer branches; WideBP-75 already matches the accuracy of Relay-601 with a quarter of the area of WideBP-300.
Future work further includes sliding-window decoding of long experiments\cite{Skoric,GDG} and the correlated decoding of logical operations\cite{Cain}.

\section*{Methods}
\subsection*{Circuits, noise and error rates}
The circuits of the $[[144,12,12]]$ and $[[288,12,18]]$ BB codes are those of the Relay-BP repository\cite{RelayBP}, those of the $[[450,32,8]]$ HP code those of the Beam Search repository\cite{BeamSearch}, and those of the $[[472,122,16]]$ code are built with the package of its authors\cite{LeeUltra}.
All circuits are under uniform circuit-level depolarizing noise of strength $p$, with a fault at every location of the circuit: a two-qubit depolarizing channel after every two-qubit gate, a flip of probability $p$ after every reset and of every measurement outcome, and a single-qubit depolarizing channel on every qubit left idle in a layer of gates.

The $[[144,12,12]]$ and $[[288,12,18]]$ BB codes have rounds of CNOT depth $7$ and run $N_{\mathrm r}=12$ and $N_{\mathrm r}=18$ rounds; of the $[[288,12,18]]$ BB code we decode the $Z$-memory experiment only, so that $L_X=0$ for it below.
The $[[450,32,8]]$ HP code measures its $Z$ checks with CZ gates, in rounds of depth $8$, runs $N_{\mathrm r}=8$ rounds, and has a single-qubit depolarizing channel after every reset in place of the flip.
The $[[472,122,16]]$ PP code has rounds of CNOT depth $8$ and runs $N_{\mathrm r}=20$ rounds; of this code we decode the $X$-memory experiment only, so that $L_Z=0$ for it below (Supplementary Table~1).
Using the QEDist package and its modifications\cite{QEDist,LeeGroupValued}, we verify circuit distances of $10$, $16$, $8$ and $13$ for the circuits of the $[[144,12,12]]$, $[[288,12,18]]$, $[[450,32,8]]$ and $[[472,122,16]]$ codes, respectively.

A shot fails if its estimate predicts any of the $k$ logical observables wrongly.
With $L_X$ and $L_Z$ the fractions of failed shots in the $X$- and $Z$-memory experiments of $N_{\mathrm r}$ rounds, the LER per round that we report is
\begin{equation}
 \mathrm{LER}=1-\bigl[(1-L_X)(1-L_Z)\bigr]^{1/N_{\mathrm r}}.
 \label{eq:lerround}
\end{equation}
All shaded intervals of the LER are $95\%$ Clopper--Pearson intervals\cite{ClopperPearson}, propagated through equation~\eqref{eq:lerround}.
On the $[[144,12,12]]$ BB code with $XZ$ decoding, every decoder is sampled toward $300$ failures in each memory basis at each $p$; at $p=0.1\%$, where this would require too many shots, it records at least $100$ failures over the two bases, so that its interval stays within about $\pm20\%$ of its LER.

Algorithm~\ref{alg:sets} builds the pruning sets one after another, so the ensembles are nested: WideBP-$B_2$ contains the branches of WideBP-$B_1$ for $B_1<B_2$, and one run of WideBP-$300$ gives the results of every smaller width on the same shots.

\subsection*{BP update rules}
Branch $b$ decodes on $H_b$, the matrix $H$ without the columns of its pruning set $\mathcal U_b$, and runs min-sum BP with a memory term on the decoding graph of $H_b$, a bipartite graph with one node per fault and one per detector, joined where $(H_b)_{ij}=1$.
Each fault $j$ has the neighbors $\mathcal N_v(j)=\{i:(H_b)_{ij}=1\}$, the detectors it flips, and each detector $i$ the neighbors $\mathcal N_c(i)=\{j:(H_b)_{ij}=1\}$, the faults that flip it.
All quantities are LLRs, positive when a fault more likely did not occur.
The messages $\mu_{b,j\to i}^{(t)}$ from faults to detectors and $\nu_{b,i\to j}^{(t)}$ from detectors to faults start from $\mu_{b,j\to i}^{(0)}=\beta_{b,j}^{(0)}=\Lambda_j$, and iteration $t$ performs three updates.

At each detector, the message to fault $j$ is
\begin{equation}
\begin{split}
 \nu_{b,i\to j}^{(t)}=\alpha_t(-1)^{s_i}
 &\prod_{j'\in\mathcal N_c(i)\setminus\{j\}}\operatorname{sgn}(\mu_{b,j'\to i}^{(t-1)})\\
 &\times\min_{j'\in\mathcal N_c(i)\setminus\{j\}}|\mu_{b,j'\to i}^{(t-1)}|.
\end{split}
\end{equation}
The syndrome bit $s_i$ flips its sign.
As in min-sum, its sign is otherwise the product of the signs of the other incoming messages, the exclusive-OR of their hard decisions, and its magnitude is the smallest of their magnitudes.
The factor $\alpha_t=1-2^{-t}$ follows an earlier min-sum decoder of quantum LDPC codes\cite{Roffe}.

At each fault, the messages of its detectors are added to its effective prior $\beta_{b,j}$, which starts at the prior LLR $\Lambda_j$:
\begin{equation}
\begin{aligned}
 \mu_{b,j\to i}^{(t)}&=\beta_{b,j}^{(t-1)}+\sum_{i'\in\mathcal N_v(j)\setminus\{i\}}\nu_{b,i'\to j}^{(t)},\\
 \ell_{b,j}^{(t)}&=\beta_{b,j}^{(t-1)}+\sum_{i\in\mathcal N_v(j)}\nu_{b,i\to j}^{(t)}.
\end{aligned}
\end{equation}
The message to detector $i$ excludes the message from $i$; the marginal $\ell_{b,j}^{(t)}$ includes all of them and gives the estimate $\hat e_{b,j}^{(t)}=\ind[\ell_{b,j}^{(t)}<0]$, with $\hat e_{b,j}^{(t)}=0$ for the pruned faults $j\in\mathcal U_b$.

Finally, the memory term sets the effective prior of the next iteration to a mixture of the prior and the marginal\cite{KuoLai,EWAInit,RelayBP},
\begin{equation}
 \beta_{b,j}^{(t)}=(1-\gamma)\Lambda_j+\gamma \ell_{b,j}^{(t)},
\end{equation}
so that the marginal of an iteration carries over to the next in proportion to the memory strength $\gamma$, which damps the oscillations of BP on degenerate codes.
Prior LLRs are clipped to $[-20,20]$, and so is every fault-to-detector message and effective prior after it is computed.

\subsection*{Parameter selection}
WideBP has three structural parameters, the width $B$, the iteration cap $T$ and the quorum $q$, and its branches the memory strength $\gamma$ of their BP update.
Supplementary Figs.~7 and~8 give the trends in $B$, $T$ and $q$ on the $[[144,12,12]]$ BB code at $p=0.3\%$.
The width $B$ is left free, as the parameter that sets the LER and the latency (Figs.~\ref{fig:intro}b and~\ref{fig:ler}b).
On the $[[144,12,12]]$ BB code the LER levels off near $T=150$, and we fix $T=150$.
On the $[[288,12,18]]$ BB and $[[472,122,16]]$ PP codes, increasing $T$ to $600$ lowers the LER, and Fig.~\ref{fig:codes} shows both caps.
The quorum trades LER against depth, and we fix $q=5$, beyond which the LER falls little while the depth continues to grow.

For each code, we choose the memory strength $\gamma\in\{0.1,0.2,0.3\}$ to minimize the LER of WideBP-150. The selected value is $0.2$ on every code except the HP code, where it is $0.1$ (Supplementary Table~1). For layered WideBP in the comparison with GARI, we also use $\gamma=0.1$.
Algorithm~\ref{alg:sets} constructs each pruning set until no further eligible fault can be added. For the HP code, we additionally cap each set at $1{,}845$ faults, $10\%$ of its DEM faults; this cap is chosen jointly with the memory strength to minimize the LER (Supplementary Table~1). No other parameter is tuned.

\subsection*{Degenerate triple search}
Triples are abundant in circuit-level DEMs. For nonidentity single-qubit Pauli operators $\sigma$ and $\tau$, the two-qubit Pauli operator $\sigma\otimes\tau$ is the product of $\sigma\otimes I$ and $I\otimes\tau$. Their detector and observable flip patterns therefore sum to zero over $\mathbb F_2$, giving a degenerate triple whenever they correspond to three distinct nonzero DEM columns.
Since the columns of a triple sum to zero (equation~\eqref{eq:triple}), each row has either zero or two nonzero entries across the three columns. We therefore find all triples of $A=[H;O]$ by enumerating pairs of columns that share a nonzero row and checking whether their sum is another column.
The search is done offline once per DEM and takes $1$ second on the $[[144,12,12]]$ BB code on one CPU core. In the $Z$-memory DEM of this code, every fault belongs to at least one triple.

\subsection*{Design choices of the pruning sets}
Equation~\eqref{eq:onerule} allows any one member of a triple to be pruned, and Algorithm~\ref{alg:sets} prunes the eligible member of smallest prior probability.
Let $\mathcal T=\{j,u,v\}$ be a triple and, without loss of generality, let $j$ be the selected member.
Pruning $j$ removes from the branch every estimate that contains $j$.
On a shot whose error contains $j$, the branch therefore cannot return the error itself. To decode correctly, it must find a degenerate substitute; flipping $\mathcal T$ removes $j$ and toggles $u$ and $v$.
Such shots occur with probability $p_j$, so pruning the least probable member makes them as rare as possible.
For the single-fault error $\{m\}$, $m\in\mathcal T$, replacing it by $\mathcal T\setminus\{m\}$ changes the cost $\kappa$ of equation~\eqref{eq:select} by
\begin{equation}
 \Delta\kappa_m=\Lambda(\mathcal T)-2\Lambda_m,\qquad
 \Lambda(\mathcal T)=\Lambda_j+\Lambda_u+\Lambda_v,
\end{equation}
which is minimized by choosing the eligible member with the largest $\Lambda_m$, namely $j$. For these single-fault errors, pruning $j$ therefore minimizes both the probability that a substitute is needed and its cost increase.

A correct substitute can cost more than a candidate in a wrong logical class from another branch. This motivates selecting the estimate by logical class (equation~\eqref{eq:select}) rather than by cost or by the first branch to converge, as earlier ensemble decoders do\cite{Geiselhart,AutDEC,GARI}.
Since success depends only on the coset, WideBP votes on the logical class and uses the cost only within the classes with the most votes.
On the same candidates, this class vote gives a lower LER than a selection by least cost (Supplementary Fig.~7b).

The visiting order spreads the pruned faults over the branches.
We quantify the contribution of each design choice of Algorithm~\ref{alg:sets} by changing one choice at a time (Supplementary Table~2 and Supplementary Note~1).
Without equation~\eqref{eq:onerule}, two branches share $63\%$ of their pruned faults instead of $37\%$, and the LER of WideBP-150 rises from $3.4\times10^{-5}$ to $9.9\times10^{-5}$.
Pruning the most probable member of each triple raises it to $5.3\times10^{-5}$; a member chosen at random leaves it unchanged but lengthens the mean depth from $8.5$ to $9.5$ iterations.
Visiting the triples in random order raises the shared fraction to $44\%$ and the LER by $11\%$.
Uniformly random sets of the same sizes leave $22\%$ of their pruned faults without a substitute and raise the LER by about two-thirds ($5.8\times10^{-5}$). Sets of the same sizes that prune all three faults of every visited triple leave $38\%$ without a substitute and raise the LER $7$-fold ($2.5\times10^{-4}$).

\subsection*{Properties of the pruning sets}
A branch can only return errors that avoid its pruned faults, $e_j=0$ for all $j\in\mathcal U_b$, and the shot succeeds when the returned error lies in the coset of the actual error.
The rule leaves such an error in every coset.
\begin{proposition}
\label{prop:span}
If every pruned fault lies in a triple, a set satisfying equation~\eqref{eq:onerule} empties no coset: for every error $\mathbf e$, the coset $\mathcal C_{\mathbf e}$ holds an error $\widetilde{\mathbf e}$ with $\widetilde e_j=0$ for all $j\in\mathcal U_b$.
\end{proposition}
\begin{proof}
For every $j\in\mathcal U_b$ choose a triple $\mathcal T_j=\{j,u_j,v_j\}$ through $j$.
By equation~\eqref{eq:onerule}, $\mathcal T_j$ meets $\mathcal U_b$ only in $j$.
Map an error $\mathbf e$ to
\begin{equation}
 F(\mathbf e)=\mathbf e+\sum_{j\in\mathcal U_b}e_j\,\ind_{\mathcal T_j},
 \label{eq:substitute}
\end{equation}
which adds the triple $\mathcal T_j$ for every pruned fault $j$ that $\mathbf e$ contains.
Since $A\ind_{\mathcal T_j}=\mathbf 0$, $AF(\mathbf e)=A\mathbf e$, so $F(\mathbf e)$ lies in the coset of $\mathbf e$.
A pruned fault $j$ lies in $\mathcal T_j$ and in no other $\mathcal T_i$, which meets $\mathcal U_b$ only in $i$, so $[F(\mathbf e)]_j=e_j+e_j=0$, and $\widetilde{\mathbf e}=F(\mathbf e)$.
\end{proof}
Whatever the error, every branch can thus still return a correct estimate; whether BP finds one is not guaranteed.
The map $F$ also bounds the weight of this estimate.
With $\mathcal K_b$ the faults outside $\mathcal U_b$, $F(\mathbf e)$ removes each pruned fault of $\mathbf e$ and flips two faults of $\mathcal K_b$ for each, so
\begin{equation}
 \operatorname{wt}F(\mathbf e)\le\operatorname{wt}\mathbf e_{\mathcal K_b}
 +2\operatorname{wt}\mathbf e_{\mathcal U_b}\le2\operatorname{wt}\mathbf e.
 \label{eq:wtbound}
\end{equation}
The pruned graph thus keeps a degenerate error of at most twice the weight of the error itself.
This substitute error is generally heavier than the error, as each pruned fault is replaced by two, and BP, which favours light errors, finds it less easily; this raises the LER of a single branch (Fig.~\ref{fig:diversity}a).
Larger degenerate sets would loosen this bound, so the pruning sets are built on triples, the smallest degenerate sets.

Proposition~\ref{prop:span} gives a sufficient condition.
The next proposition counts the cosets that remain nonempty after pruning and the errors retained in each. It applies to any pruning set $\mathcal U$, including sets that violate equation~\eqref{eq:onerule}.
Write $A_{\mathcal K}$ for the columns of $A$ outside $\mathcal U$, $r=\rank A$ and $\Delta r=r-\rank A_{\mathcal K}$ for the rank deficiency.
\begin{proposition}
\label{prop:count}
Of the $2^{r}$ cosets, exactly $2^{r-\Delta r}$ hold errors that avoid $\mathcal U$ ($e_j=0$ for all $j\in\mathcal U$).
In every one of these cosets, the errors that avoid $\mathcal U$ make up the same fraction, $2^{\Delta r-|\mathcal U|}$, of its errors.
\end{proposition}
\begin{proof}
A coset is the solution set of $A\mathbf e=\mathbf c$ for a $\mathbf c$ in the column space of $A$, which has $2^{r}$ elements.
For any one solution $\mathbf e_0$, the solutions are $\mathbf e_0+\mathbf z$ with $A\mathbf z=\mathbf 0$, so every coset holds as many errors as the kernel of $A$, that is $2^{N_f-r}$.

The errors of the coset that avoid $\mathcal U$ are the solutions $\mathbf x\in\mathbb F_2^{N_f-|\mathcal U|}$ of $A_{\mathcal K}\mathbf x=\mathbf c$.
Such solutions exist exactly when $\mathbf c$ lies in the column space of $A_{\mathcal K}$, which has $2^{r-\Delta r}$ elements; this counts the cosets that keep errors avoiding $\mathcal U$.

When they exist, the same argument with $A_{\mathcal K}$ in place of $A$ shows that they number as many as the kernel of $A_{\mathcal K}$.
Its dimension is the number of kept faults minus the rank, $(N_f-|\mathcal U|)-(r-\Delta r)$, so the coset keeps $2^{N_f-|\mathcal U|-r+\Delta r}$ errors that avoid $\mathcal U$.
Divided by its $2^{N_f-r}$ errors, this is the fraction $2^{\Delta r-|\mathcal U|}$, which does not depend on $\mathbf c$.
\end{proof}
Under the conditions of Proposition~\ref{prop:span}, every pruned column is the sum of two columns outside $\mathcal U_b$, $\mathbf a_j=\mathbf a_{u_j}+\mathbf a_{v_j}$, so $\Delta r=0$: pruning empties no coset, so that no logical class is lost, and keeps the same fraction $2^{-|\mathcal U_b|}$ of every coset.
In the toy DEM of Fig.~\ref{fig:toy}, $\mathcal U=\{v_2,w_1\}$ keeps one error of each of the $16$ cosets, whereas $\mathcal U=\{v_1,v_2\}$ has $\Delta r=1$ and reaches only $8$ cosets, with two errors in each; the coset of the error $\{v_2\}$ is among those lost (Fig.~\ref{fig:toy}d, right).
The fraction counts error patterns, not their probability mass, which still depends on the fault priors.

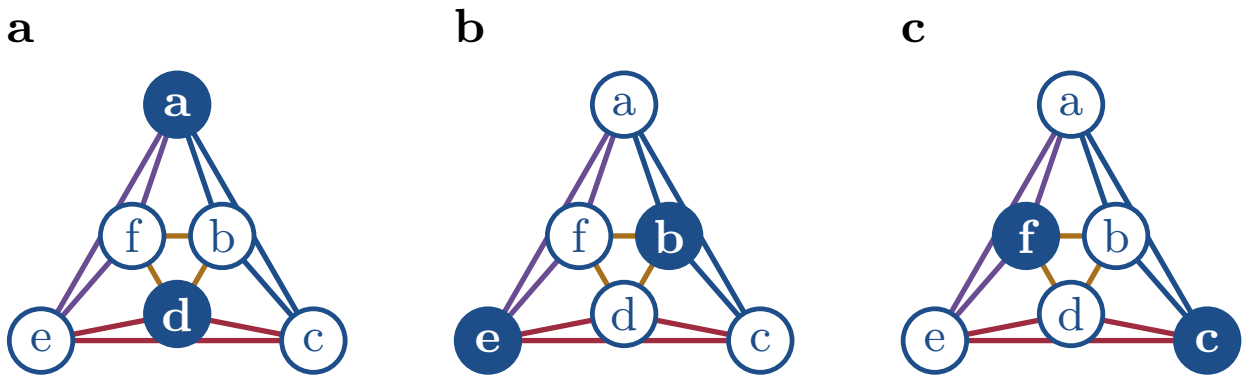
\begin{figure}[t]
\centering
\subfloat[\label{fig:tg:b1}]{\begin{tikzpicture}[scale=.8]\wbTripleGraph{1}{0}{0}{1}{0}{0}\end{tikzpicture}}\qquad
\subfloat[\label{fig:tg:b2}]{\begin{tikzpicture}[scale=.8]\wbTripleGraph{0}{1}{0}{0}{1}{0}\end{tikzpicture}}\qquad
\subfloat[\label{fig:tg:b3}]{\begin{tikzpicture}[scale=.8]\wbTripleGraph{0}{0}{1}{0}{0}{1}\end{tikzpicture}}
\caption{\textbf{Pruning sets on a triple graph.} \textbf{a}--\textbf{c} The
sets of branches $1$ to $3$ built by Algorithm~\ref{alg:sets} (filled
circles) on the triple graph of the triples $\{a,b,c\}$, $\{c,d,e\}$,
$\{e,f,a\}$ and $\{b,d,f\}$, one triangle per triple, all faults equally
probable. Each set holds one fault of every triple and admits no other, a
maximal independent set (Proposition~\ref{prop:maximal}); the three sets are
disjoint, so every fault is pruned once and the overlaps add up to zero, the
smallest sum (Proposition~\ref{prop:overlap}).}
\label{fig:tg}
\end{figure}

The rule takes a simple form on the triple graph $\mathcal G$ of $\mathfrak T$.
Its vertices are the faults, and two faults are joined by an edge when they lie in a common triple,
\begin{equation}
 \{j,u\}\in E(\mathcal G)\Leftrightarrow j\ne u\ \text{and}\ \{j,u\}\subset\mathcal T\
 \text{for a triple}\ \mathcal T,
 \label{eq:triplegraph}
\end{equation}
so that every triple is a triangle of $\mathcal G$.
Figure~\ref{fig:tg} shows the triple graph of four triples on six faults, $\{a,b,c\}$, $\{c,d,e\}$, $\{e,f,a\}$ and the implied $\{b,d,f\}$.
Equation~\eqref{eq:onerule} says that $\mathcal U_b$ is an independent set of $\mathcal G$, and a fault can be added to $\mathcal U_b$ without violating equation~\eqref{eq:onerule} if neither it nor any of its neighbors in $\mathcal G$ is in $\mathcal U_b$.

\begin{proposition}
\label{prop:maximal}
Every set $\mathcal U_b$ built by Algorithm~\ref{alg:sets} satisfies equation~\eqref{eq:onerule}, so it is an independent set of $\mathcal G$.
If every fault lies in a triple, the set is also maximal: no fault can be added to it without breaking equation~\eqref{eq:onerule}.
\end{proposition}
\begin{proof}
A fault enters $\mathcal U_b$ only when the set with it still satisfies equation~\eqref{eq:onerule}, so the final set satisfies it.
Let $j$ be a fault outside the final set and $\mathcal T$ a triple through $j$, and consider the visit of $\mathcal T$.
If $\mathcal M_b(\mathcal T)$ is not empty, a member $u$ of $\mathcal T$ is in $\mathcal U_b$ afterwards, and $u\ne j$ since $j$ is not in the final set.
If $\mathcal M_b(\mathcal T)$ is empty, adding $j$ already broke equation~\eqref{eq:onerule}, so $j$ lay in a common triple with a member $u$ of $\mathcal U_b$.
Faults never leave $\mathcal U_b$, so in both cases $j$ and the member $u$ of the final set lie in a common triple, and adding $j$ would break equation~\eqref{eq:onerule}.
\end{proof}

The pruning-count order of Algorithm~\ref{alg:sets} spreads the sets over the ensemble.
With $n_j=|\{b:j\in\mathcal U_b\}|$ the number of branches that prune fault $j$, the overlap of the sets depends only on how often each fault is pruned.
\begin{proposition}
\label{prop:overlap}
The overlaps of all pairs of sets add up to
\begin{equation}
 \sum_{b<b'}|\mathcal U_b\cap\mathcal U_{b'}|=\sum_j\binom{n_j}{2},
\end{equation}
and, for a given total $\sum_jn_j=\sum_b|\mathcal U_b|$, this sum is smallest exactly when the $n_j$ differ by at most one.
\end{proposition}
\begin{proof}
Both sides count the pairs of sets that contain a fault, summed over the faults: a fault pruned by $n_j$ branches lies in $\binom{n_j}{2}$ of the intersections.
If $n_i\ge n_k+2$ for two faults, moving one unit from $n_i$ to $n_k$ leaves the total unchanged and changes the sum by $\binom{n_i-1}{2}-\binom{n_i}{2}+\binom{n_k+1}{2}-\binom{n_k}{2}=n_k-n_i+1<0$, so a smallest sum has all $n_j$ within one of each other.
For a given total, the $n_j$ within one of each other take the values $m$ and $m+1$ with fixed multiplicities, so all such assignments give the same sum.
\end{proof}
Algorithm~\ref{alg:sets} aims at this balance by preferring, at every branch, the faults that the earlier branches pruned least; Supplementary Table~3 lists the first sets.
In the $Z$-memory experiment of the $[[144,12,12]]$ BB code with $B=150$, the overlaps add up to $1.16$ times the smallest sum (Supplementary Table~2).
On the triple graph of Fig.~\ref{fig:tg}, with all faults equally probable, each of the first three sets holds one fault of every triple, and each set moves to faults that the earlier sets left in place.

Since Algorithm~\ref{alg:sets} builds the sets one after another, the ensembles are nested, which makes the depth monotone in the width.
\begin{proposition}
\label{prop:depth}
For fixed $q$ and $T$, the depth of WideBP-$(B+1)$ on a shot is at most that of WideBP-$B$.
\end{proposition}
\begin{proof}
The branches share only the stop, so each branch converges at the same iteration $t_b$ in every ensemble that contains it.
If WideBP-$B$ reaches its quorum at $t^\star\le T$, its $q$ converged branches converge by $t^\star$ in WideBP-$(B+1)$ as well, so it stops no later; otherwise the depth of WideBP-$B$ is already the largest possible, $T$.
\end{proof}

\subsection*{Comparison decoders}
Every comparison decoder but BP runs in the released implementation of its authors with the settings of its paper.
\begin{itemize}
\item \textbf{BP}: a single branch on the unpruned $H$ with the update rules of WideBP.
\item \textbf{BP-OSD}: the \texttt{ldpc} package\cite{Roffe,ldpcSoftware} with $10^4$ iterations, $\alpha_t$ and combination-sweep OSD of order $10$.
\item \textbf{Relay-BP}\cite{RelayBP}: a first leg of $80$ iterations with memory strength $0.125$, further legs of $60$ iterations with memory strengths drawn uniformly from $[-0.24,0.66]$ ($[-0.161,0.815]$ on the $[[288,12,18]]$ BB code). We use the two settings of the paper: $R=601$ legs with a stop once five legs have converged, returning the least-cost of their estimates, and $R=301$ legs with a stop at the first converged leg. The other codes are decoded by Relay-601; the HP and PP codes, which the Relay-BP paper does not treat, use the settings of the $[[144,12,12]]$ BB code.
\item \textbf{Beam Search}\cite{BeamSearch}: beam widths $8$, $32$ and $64$ with iteration caps of $230$, $340$ and $640$, returning the first converged estimate (one result; the paper's configurations
\texttt{beam8\_230iters}, \texttt{beam32\_340iters} and
\texttt{beam64\_640iters}). It runs its paths in turn on
one core, as its paper does; its depth is the critical path, as if its paths ran in parallel, and its operations count every iteration it runs.
\item \textbf{AutDEC}\cite{AutDEC}: BP branches, one per element of the automorphism group of the decoding graph of $H$ (order $72$ on the $[[144,12,12]]$ BB code), with $10^4$ iterations.
\item \textbf{BP-SF}\cite{BPSF}: $100$ iterations, the $50$ most oscillating bits and up to $100$ trials, run in its serial mode until one converges. Its depth counts the first BP run and the longest trial up to the returned one, as if the trials ran in parallel.
\item \textbf{GARI}\cite{GARI}: $M=24$ and $48$ layered branches of $400$ iterations with the detectors of both types, on $H_{\mathrm{GARI}}$, which its released code builds from the same circuit.
Its latency in clock cycles is $10+1{,}728\,i$ for the $i$ iterations that its released code reports, as its FPGA decoder counts them\cite{GARIFPGA}.
With a flooding schedule added to its code and nothing else changed, its branches return the same estimates in the same number of iterations, $82$ on average.
\end{itemize}
We do not compare decoders evaluated only under code-capacity noise, Restart Belief\cite{RestartBelief}, check-agnosia\cite{CheckAgnosia} and the affine subcode ensemble\cite{Wursthorn}, nor the graph-derived subcode ensemble\cite{Tandler}, which in its own circuit-level results on the $[[72,12,6]]$ and $[[90,8,10]]$ BB codes is less accurate than BP-OSD.

\subsection*{Second stage by mixed-integer programming}
On the $[[472,122,16]]$ PP code at $p=0.15\%$ ($X$-memory experiment, $2\times10^7$ shots), a shot goes to the second stage when no branch of WideBP-300 ($T=600$) has reproduced the syndrome at the end, or when no leg of Relay-601 has converged.
The second stage finds the most likely error with the syndrome by minimizing $\sum_j\Lambda_je_j$ subject to $H\mathbf e=\mathbf s$ over $\mathbb F_2$. We express the parity constraints using one integer slack variable per detector and solve the resulting mixed-integer program with Gurobi\cite{Gurobi} (version~14) on one thread.
We follow the settings of the telescoping decoder\cite{Mitten}: the solver parameters of its released code, with a time limit of one hour ($3{,}600$\,s) per shot. If the solver reaches this limit, we accept its best solution only when the relative optimality gap is below $0.1$; otherwise the shot counts as a failure.
The latency of a shot that reaches the second stage adds the wall-clock time of the solver to that of the first stage.

\subsection*{Operation counting}
\label{sec:counting}
One min-sum iteration on a check matrix with $E$ nonzero entries, the edges of its decoding graph, costs $2E$ additions at the fault nodes, $(d_c+\lceil\log_2d_c\rceil-2)N_d$ comparisons at the detectors, of mean degree $d_c=E/N_d$ (finding the smallest and the second smallest of the incoming magnitudes\cite{Knuth}), $2E$ exclusive-ORs for the signs of the outgoing messages, and $2E$ operations to form them, a choice between the two smallest magnitudes and a sign multiplication for each\cite{HuMinSum}.
The memory term (WideBP, Relay-BP) adds $2N_f$ multiplications and $N_f$ additions per iteration and the normalization $\alpha_t$ (WideBP, BP, BP-OSD) $2N_d$ multiplications; a WideBP branch is counted on $H_b$, without the columns of its set.
Beam Search accumulates the marginal of every fault over the iterations of a path, $N_f$ additions per iteration, and at the end of every child path scores the path by the sum of the accumulated magnitudes ($N_f$ additions), chooses the next fault to fix as the one of smallest accumulated magnitude ($N_f$ comparisons) and inserts the path into the beam of the $w$ best ($\log_2w$ comparisons).
On each shot whose BP does not converge, OSD is charged for reliability ordering and Gaussian elimination, followed by a combination sweep. A sweep of order $\lambda$ tests $N_f-\rank H+\lambda(\lambda-1)/2$ trial solutions, each requiring one forward substitution, one back substitution and one cost evaluation.
The normalized depth weights the depth of a decoder by $\eta$, the ratio of its operations per BP iteration to those of one plain min-sum iteration on $H$, without the path scoring and fault fixing of Beam Search and the OSD of BP-OSD.
On the $[[144,12,12]]$ BB code, $\eta$ lies between $1.01$ and $1.13$ for the comparison decoders and between $0.77$ and $0.79$ for WideBP, whose branches iterate on their smaller $H_b$.

\subsection*{Latency measurement on the CPU}
The latencies of Table~\ref{tab:compare} were measured on one AMD EPYC 7763 CPU ($64$ cores) at a clock of $2.45$\,GHz.
At $p=0.1\%$, $5\times10^5$ shots of each memory basis were timed for every configuration.
Each comparison decoder ran on one core.
At low physical error rates such as $p=0.1\%$, shots that reach the iteration cap are too rare to be timed directly, so we calculate the worst-case BP latency by multiplying the maximum iteration count by the mean time per iteration.
The other codes (Fig.~\ref{fig:codes}) were timed in the same way at the $p$ of the figure.

WideBP ran with each branch on its own core for $B\le60$, which fits on the $64$ cores of the CPU.
Beyond $B=60$, the timing emulates a CPU with a core for every branch: every shot is first decoded once with all $B$ branches, untimed, which gives every $t_b$ and the depth $D$ (equation~\eqref{eq:cost}).
The branches are then timed in groups of $50$, with one core per branch and the groups processed sequentially on the same shots. Branch $b$ runs $\min\{t_b,D\}$ iterations as in a single run, and the emulated latency of each shot is the longest of its group timings.
To check this emulation, we also time WideBP-50 and WideBP-60, which fit on the CPU, in two groups of $25$ and $30$ branches, respectively, and compare with their direct timing. The mean latencies agree within $2\%$ (Supplementary Fig.~2), supporting the emulation of a CPU with enough cores.
With all its branches on a single core, taking turns, WideBP-300 instead needs $14$\,ms per round on average, against $1.4$\,ms for Relay-601, so its low latency relies on running the branches in parallel (Supplementary Fig.~2).

Beam Search runs the $2w$ paths of a round one after another, as its released code does, and its worst-case latency is that of all paths of every round run to their end.
Its message store is allocated once and reused across shots, which leaves its output unchanged.

\subsection*{Hardware implementation}
The block of Fig.~\ref{fig:hw}b is placed and routed in Synopsys Fusion Compiler for a $28$-nm CMOS process at $500$\,MHz with a $1.0$\,V supply.
The detector rows are reordered so that the pipeline runs without stalls.
Messages have $7$ bits (a sign bit and a $6$-bit magnitude), priors $7$ bits (unsigned) and marginals $10$ bits (a sign bit and a $9$-bit magnitude), and a shift implements the memory strength $\gamma=1/8$.
Each branch updates the syndrome of its estimate whenever a fault flips, and it stops once this syndrome equals the measured one.
Adding branches adds no latency, because the branches exchange no state; a wider ensemble instead costs area and energy.
In each memory basis, each further branch adds an estimated $0.32$\,mm$^2$ and $0.030\,\mu$J per round, whereas the control and the vote remain one per basis.
From $B=10$ to $300$, the area of the decoders of both memory bases grows from $6.6$ to $191$\,mm$^2$, and the energy per round at $p=0.1\%$ from $1.06$ to $18.4\,\mu$J.

\subsection*{Use of AI tools}
Claude (Anthropic) assisted in writing and running the simulation and analysis code and in drafting and editing the manuscript.
The authors reviewed and verified all code, results and text, and take full responsibility for the content.

\section*{Data availability}
The data behind the figures and tables will be made publicly available together with the code.

\section*{Code availability}
The WideBP decoder and the scripts that reproduce the results will be made publicly available.

\section*{Acknowledgements}
This work was supported in part by the National Research Foundation of Korea (NRF) grant funded by the Korea Government (MSIT) under Grant \mbox{RS-2026-25602443}, and in part by the Institute of Information and Communications Technology Planning and Evaluation (IITP) grant funded by the Korea Government (MSIT) (Network Research Center: Advanced Channel Coding and Channel Estimation Technologies for Wireless Communication Evolution) under Grant \mbox{RS-2024-00398449}.

\section*{References}
\renewcommand{\refname}{}

\onecolumn
\FloatBarrier
\setcounter{figure}{0}\setcounter{table}{0}
\renewcommand{\figurename}{Supplementary Fig.}
\renewcommand{\tablename}{Supplementary Table}
\renewcommand{\theHfigure}{S\arabic{figure}}
\renewcommand{\theHtable}{S\arabic{table}}
\setlength{\parskip}{4pt}
\begin{center}{\LARGE\bfseries Supplementary Information}\end{center}

\FloatBarrier
\section*{Supplementary Figures}

\begin{figure}[!htbp]
\centering
\includegraphics{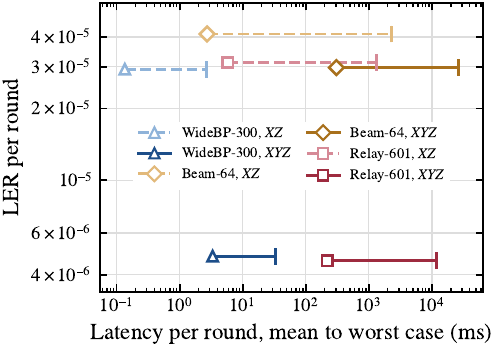}
\caption{\textbf{$XYZ$ decoding.} $[[144,12,12]]$ BB code, $Z$-memory experiment,
$p=0.3\%$. LER per round against the latency per round, from the mean (open
marker) to the worst case (bar), of WideBP-300, Beam-64 and Relay-601 with
$XZ$ and $XYZ$ decoding, Relay-BP with the $XYZ$ settings of its
paper\cite{RelayBP}. $XYZ$ decoding lowers the LER of
WideBP-300 and Relay-601 $6$-fold to $7$-fold and that of Beam-64 $1.4$-fold, but lengthens the mean latency of every decoder by more than an order
of magnitude, as each shot takes more iterations, each on a check matrix with
$13$-fold more nonzero entries. With $XYZ$ decoding, WideBP-300 matches the
LER of Relay-601 with a $66$-fold shorter mean latency and a $348$-fold shorter
worst-case latency.}
\end{figure}

\begin{figure}[!htbp]
\centering
\includegraphics[width=\textwidth]{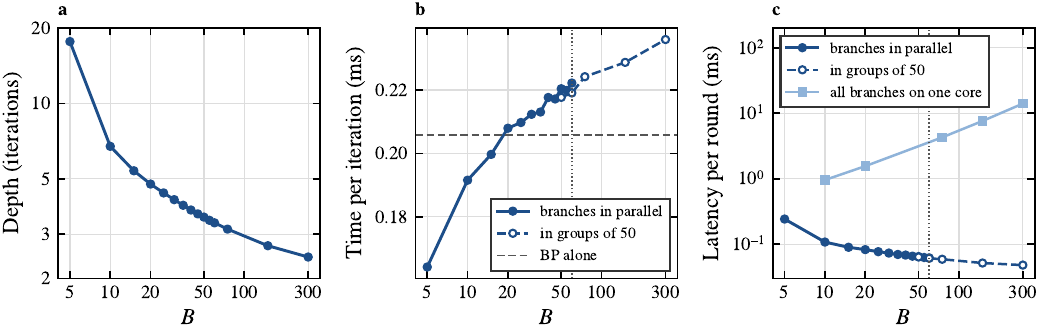}
\caption{\textbf{Latency of WideBP on the CPU against its width.}
$[[144,12,12]]$ BB code, $p=0.1\%$, branches in parallel (Methods). \textbf{a} Mean
depth. \textbf{b} Time per iteration. \textbf{c} Mean latency per round, the
product of \textbf{a} and \textbf{b}. A wider ensemble stops after fewer
iterations, while an iteration takes only slightly longer, as it waits for the
slowest of the $B$ branches, at most $15\%$ longer than one of BP alone (grey
line); hence the latency falls as $B$ grows.
Beyond $B=60$ (dotted line) the branches are timed in groups of $50$ (dashed,
open markers); at $B=50$ and $60$, also timed in two groups of $25$ and $30$ branches, the two agree within
$2\%$. With all its branches on one core (squares in \textbf{c}), the latency
of WideBP instead grows with $B$, from $0.96$\,ms per round at $B=10$ to
$14$\,ms at $B=300$: WideBP relies on running its branches in parallel.
$5\times10^5$ shots of each memory basis were timed at $B=10$, $20$, $50$, $75$, $150$ and $300$ with the branches in parallel, and $2\times10^4$ at every other point.}
\end{figure}

\begin{figure}[!htbp]
\centering
\includegraphics[width=\textwidth]{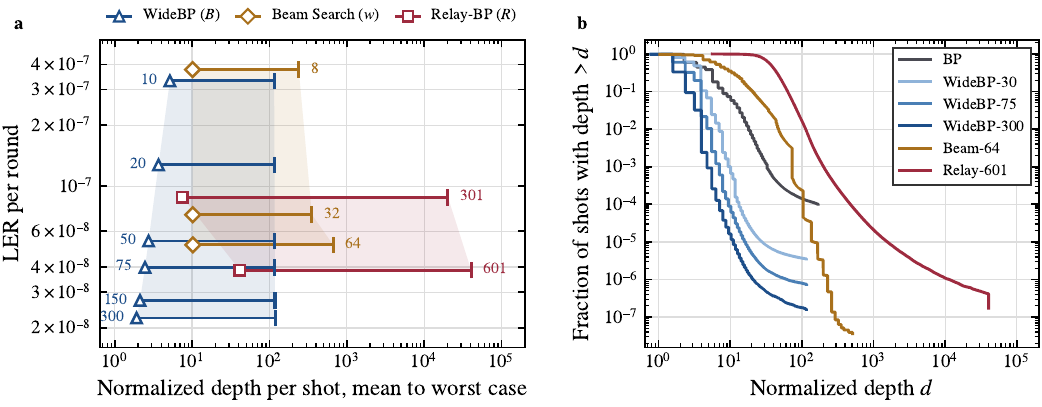}
\caption{\textbf{Normalized depth.} $[[144,12,12]]$ BB code, $p=0.1\%$, $X$-
and $Z$-memory experiments pooled, normalized depth as in Methods. \textbf{a} LER per round
against the normalized depth per shot, each configuration from its mean (open
marker) to its worst case (bar); WideBP with $B=10$ to $300$, Relay-601,
Relay-301 and Beam Search with beam widths $8$, $32$ and $64$.
\textbf{b} Fraction of shots whose normalized depth exceeds $d$. WideBP-300 is
more accurate than Relay-601 and Beam-64 with a $22$-fold and $5.4$-fold smaller
mean and a $342$-fold and $5.6$-fold smaller worst case. The depth of WideBP ends
at its cap $T=150$, whereas the distributions of Beam-64 and Relay-601 extend to their
caps of $640$ and $36{,}080$ iterations.}
\end{figure}

\begin{figure}[!htbp]
\centering
\includegraphics{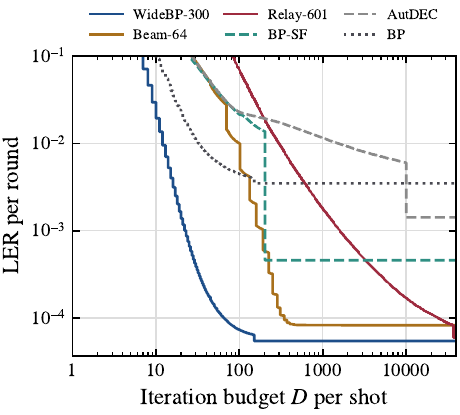}
\caption{\textbf{LER under an iteration budget.} $[[144,12,12]]$ BB code,
$p=0.3\%$, $X$ and $Z$ combined, each decoder in the configuration of
Table~2 of the main text. LER per round when a shot that needs more than $D$ iterations on its
critical path counts as a failure. WideBP-300 reaches its final LER within its cap
$T=150$; at this budget Beam-64 and Relay-601 are still at $2.1\times10^{-3}$
and $3.1\times10^{-2}$ and reach their final LER only at $640$ and $36{,}080$
iterations. BP-OSD is not shown, as its second stage is not counted in
iterations.}
\end{figure}

\begin{figure}[!htbp]
\centering
\includegraphics{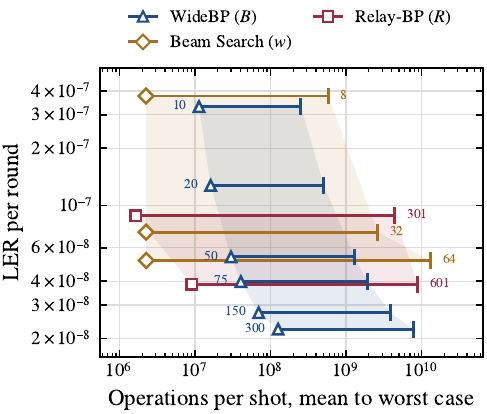}
\caption{\textbf{Operation count.} $[[144,12,12]]$ BB code, $p=0.1\%$, as in
Table~2 of the main text. LER per round against the operations per shot, each configuration from
its mean (open marker) to its worst case (bar); WideBP with $B=10$ to $300$,
Relay-601, Relay-301 and Beam Search with beam widths $8$, $32$
and $64$. WideBP needs more operations on average, WideBP-300 $14$-fold and $55$-fold
more than Relay-601 and Beam-64, but fewer in the worst case:
$7.8\times10^9$ against $8.8\times10^9$ and $1.3\times10^{10}$.}
\end{figure}

\begin{figure}[!htbp]
\centering
\includegraphics{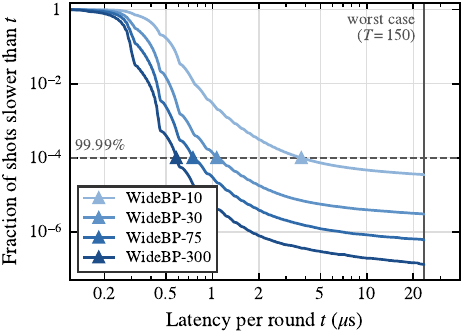}
\caption{\textbf{Latency distribution on the ASIC decoder.} Fraction of the
shots whose latency per round exceeds $t$ for WideBP-10, 30, 75 and 300 on
the $28$-nm ASIC decoder, $[[144,12,12]]$ BB code, $p=0.1\%$,
$3.7\times10^8$ simulated shots in each memory basis, the two bases pooled.
The iteration cap $T=150$ bounds every shot at $23.6\,\mu$s per round
(vertical line). $99.99\%$ of the shots of WideBP-300 take at most
$0.58\,\mu$s per round.}
\end{figure}

\begin{figure}[!htbp]
\centering
\includegraphics[width=.82\textwidth]{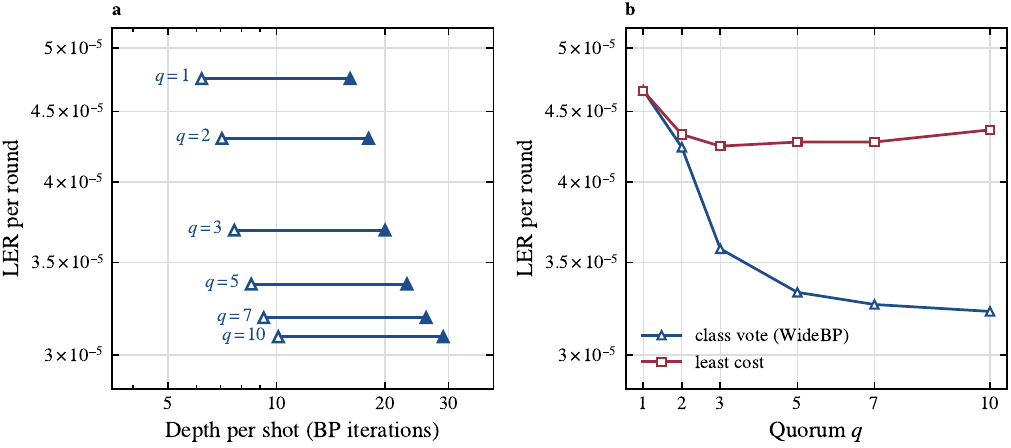}
\caption{\textbf{Quorum and selection rule.} WideBP-150 on the
$[[144,12,12]]$ BB code, $Z$-memory experiment, $p=0.3\%$. \textbf{a} LER per round against
the depth per shot for quorum $q=1$ to $10$, each from its mean (open marker)
to its 99th percentile (filled marker), the same $10^6$ shots for every $q$. A
larger quorum requires more converged branches, which lowers the LER and
lengthens the depth. \textbf{b} LER per round against $q$ when the estimate is
picked from the same candidates by the class vote proposed here
(Eq.~(1)) or, instead, by least cost; $2\times10^6$ shots. The class vote
gives the lower LER for every $q\ge2$, $3.3\times10^{-5}$ against
$4.3\times10^{-5}$ at $q=5$.}
\end{figure}

\begin{figure}[!htbp]
\centering
\includegraphics[width=.95\textwidth]{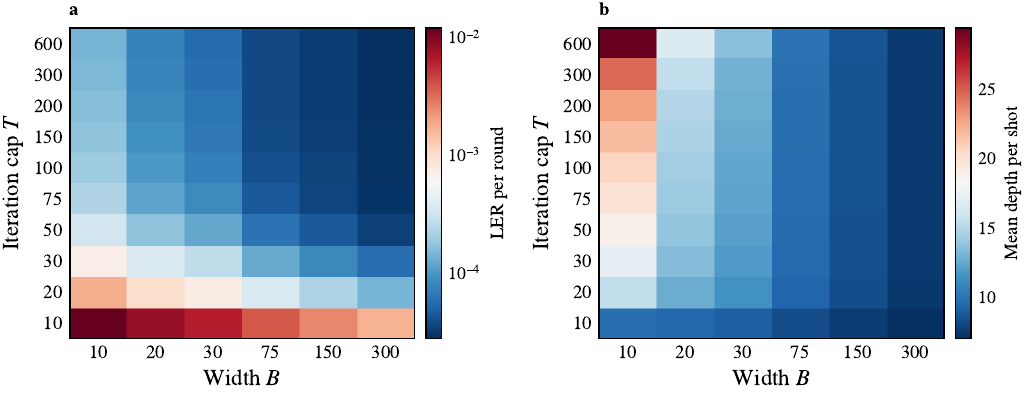}
\caption{\textbf{Width and iteration cap.} WideBP with quorum $q=5$ on the
$[[144,12,12]]$ BB code, $Z$-memory experiment, $p=0.3\%$, the same $10^6$ shots in every
cell. \textbf{a} LER per round and \textbf{b} mean depth per shot over the width
$B$ and the iteration cap $T$. The LER levels off near $T=150$: from $T=150$ to
$600$, that of WideBP-300 changes by $2\%$, while a narrow ensemble still gains
slowly at a growing depth. At every $T$, the LER continues to fall as $B$ grows to
$300$.}
\end{figure}

\FloatBarrier
\section*{Supplementary Tables}

\begin{table}[!htbp]
\caption{\textbf{Benchmark codes and WideBP settings.} Code family (BB,
bivariate bicycle; HP, hypergraph product; PP, pair partition), source of the circuits (the Relay-BP and Beam Search repositories, the authors of the code), rounds $N_{\mathrm r}$, size of the
detector error model and number of degenerate triples ($Z$-memory experiment; $X$-memory for
$[[472,122,16]]$), physical error rates, and the memory strength $\gamma$ and
iteration cap $T$ of WideBP.}
\centering\footnotesize
\begin{tabular}{l l l r r r l r r}
\toprule
Code & Type & Circuits & $N_{\mathrm r}$ & $N_d\times N_f$ & Triples & $p$ (\%) & $\gamma$ & $T$\\
\midrule
$[[144,12,12]]$ & BB & Relay\cite{RelayBP} & 12 & $936\times8{,}784$ & 8{,}640 & 0.1--0.5 & 0.2 & 150\\
$[[288,12,18]]$ & BB & Relay\cite{RelayBP} & 18 & $2{,}736\times26{,}208$ & 25{,}920 & 0.35 & 0.2 & 150, 600\\
$[[450,32,8]]$ & HP & Beam\cite{BeamSearch} & 8 & $2{,}025\times18{,}450$ & 18{,}000 & 0.15 & 0.1$^{\mathrm a}$ & 150, 600\\
$[[472,122,16]]$ & PP & authors\cite{LeeUltra} & 20 & $3{,}717\times50{,}032$ & 49{,}560 & 0.15 & 0.2 & 150, 600\\
\bottomrule
\end{tabular}
\\[2pt]{\footnotesize $^{\mathrm a}$With each pruning set stopped at $1{,}845$ faults.}
\end{table}

\begin{table}[!htbp]
\caption{\textbf{Ablation of Algorithm~2.} Each row changes one rule of
Algorithm~2 and keeps the others; the rows and columns are defined in
Supplementary Note~1. $[[144,12,12]]$ BB code, $Z$-memory experiment, $p=0.3\%$,
$T=150$, $q=5$, the same $10^6$ shots for every row (whole triples: the first
$2\times10^5$ of them). Eq.~(5) has the largest
effect: without it the branches prune largely the same faults and the LER of
WideBP-150 nearly triples. Pruning the least probable member mainly shortens
the depth.}
\label{tab:ablation}
\centering\footnotesize\setlength{\tabcolsep}{3pt}
\begin{tabular}{l cccccc cc cc}
\toprule
 & \multicolumn{6}{c}{pruning sets ($B=150$)} & \multicolumn{2}{c}{LER ($10^{-5}$)} & \multicolumn{2}{c}{mean depth}\\
\cmidrule(lr){2-7}\cmidrule(lr){8-9}\cmidrule(lr){10-11}
 & pruned & triples & no subst. & $\bar f$ & shared & overlap & & & & \\
construction & (\%) & $\ge2$ (\%) & (\%) & (\%) & (\%) & / min & $B=30$ & $B=150$ & $B=30$ & $B=150$\\
\midrule
\rowcolor{black!8}Algorithm~2 & 31.9 & 0 & 0 & 25.3 & 36.5 & 1.16 & 6.94 & 3.43 & 12.6 & 8.5 \\
without Eq.~(5) & 31.9 & 11.6 & 0.1 & 15.9 & 63.3 & 2.01 & 16.0 & 9.91 & 9.4 & 6.8 \\
member at random & 28.7 & 0 & 0 & 27.0 & 29.0 & 1.03 & 6.53 & 3.35 & 14.9 & 9.5 \\
most probable member & 26.5 & 0 & 0 & 29.5 & 44.1 & 1.70 & 9.06 & 5.32 & 19.3 & 12.2 \\
triples in random order & 31.9 & 0 & 0 & 18.1 & 43.8 & 1.39 & 7.73 & 3.81 & 10.7 & 7.1 \\
uniformly random sets & 31.9 & 24.0 & 21.8 & 31.9 & 31.9 & 1.01 & 28.6 & 5.75 & 39.0 & 16.5 \\
whole triples & 31.9 & 28.7 & 37.8 & 37.4 & 33.9 & 1.08 & 209 & 25.0 & 92.8 & 35.2 \\
BP (no pruning, $B=1$) & 0 & --- & --- & 0 & --- & --- & \multicolumn{2}{c}{178} & \multicolumn{2}{c}{15.5} \\
\bottomrule
\end{tabular}

\end{table}

\begin{table}[!htbp]
\caption{\textbf{Pruning sets.} The first 20 faults, numbered $1,\ldots,N_f$ in index order, of the
pruning set $\mathcal U_b$ of the first 8 branches built by Algorithm~2, and
the size of each set; $[[144,12,12]]$ BB code, $Z$-memory experiment, $N_f=8{,}784$ faults.}
\label{tab:sets}
\centering\footnotesize
\begin{tabular}{r r l}
\toprule
$b$ & $|\mathcal U_b|$ & faults of $\mathcal U_b$\\
\midrule
1 & 3{,}157 & 2, 3, 6, 8, 9, 10, 15, 16, 18, 21, 23, 25, 26, 34, 36, 38, 44, 46, 48, 50, \ldots\\
2 & 2{,}881 & 2, 4, 5, 16, 18, 20, 22, 24, 29, 30, 32, 39, 44, 45, 49, 51, 56, 58, 59, 61, \ldots\\
3 & 2{,}963 & 2, 4, 12, 18, 20, 22, 23, 30, 32, 34, 36, 37, 40, 45, 48, 50, 53, 54, 60, 62, \ldots\\
4 & 3{,}012 & 2, 4, 5, 8, 11, 12, 18, 20, 22, 23, 26, 31, 35, 37, 39, 40, 42, 46, 52, 58, \ldots\\
5 & 2{,}910 & 1, 3, 6, 9, 14, 16, 17, 23, 26, 28, 31, 34, 42, 44, 46, 47, 48, 51, 54, 59, \ldots\\
6 & 2{,}967 & 2, 4, 6, 7, 11, 12, 18, 20, 22, 24, 29, 30, 33, 35, 38, 44, 46, 47, 58, 60, \ldots\\
7 & 2{,}967 & 1, 4, 6, 7, 10, 14, 16, 18, 25, 30, 32, 34, 36, 38, 43, 44, 46, 47, 49, 51, \ldots\\
8 & 2{,}870 & 2, 7, 9, 10, 15, 16, 18, 20, 22, 24, 30, 34, 36, 37, 38, 44, 46, 49, 52, 58, \ldots\\
\bottomrule
\end{tabular}
\end{table}

\FloatBarrier
\section*{Supplementary Notes}

\subsection*{Supplementary Note 1: Ablation of Algorithm 2}
Supplementary Table~2 changes one rule of Algorithm~2 at a time and keeps the others.
Algorithm~2 combines three rules: at most one pruned member per triple (Eq.~(5)), the least probable member of a triple is the one pruned, and the triples are visited by their pruning count, so that a branch avoids the faults that earlier branches pruned.
The rows differ from it as follows; where a rule no longer fixes the size of a set, the set takes the size of the corresponding set of Algorithm~2.

\begin{center}\footnotesize
\begin{tabular}{l c c c}
\toprule
construction & Eq.~(5) & member pruned & order of the triples\\
\midrule
Algorithm~2 & \checkmark & least probable & pruning count\\
without Eq.~(5) & --- & least probable & pruning count\\
member at random & \checkmark & at random & pruning count\\
most probable member & \checkmark & most probable & pruning count\\
triples in random order & \checkmark & least probable & random\\
uniformly random sets & --- & --- & --- (faults drawn uniformly)\\
whole triples & --- & all three & pruning count\\
BP & \multicolumn{3}{c}{no pruning}\\
\bottomrule
\end{tabular}
\end{center}

The columns of Supplementary Table~2 are:
\begin{enumerate}
\item pruned: the mean fraction of the $N_f=8{,}784$ faults that a set prunes;
\item triples $\ge2$: the mean fraction of the triples with two or more pruned members, which Eq.~(5) keeps at zero;
\item no subst.: the mean fraction of the pruned faults of a set without a substitute, that is, with no triple whose other two members are kept;
\item $\bar f=\sum_jp_jn_j/(B\sum_jp_j)$: the prior-weighted fraction of the faults that a branch prunes, $n_j$ the number of sets that prune fault $j$;
\item shared: the mean fraction of the pruned faults of a branch that another branch also prunes;
\item overlap/min: $\sum_{b<b'}|\mathcal U_b\cap\mathcal U_{b'}|$ over its smallest value for sets of these sizes (Proposition~4 of the main text), $1$ when every fault is pruned equally often;
\item LER and mean depth: those of WideBP-30 and WideBP-150 on the same $10^6$ shots (whole triples: the first $2\times10^5$), each row compared with Algorithm~2 shot by shot (exact McNemar test).
\end{enumerate}
The first six describe the $B=150$ sets.

Eq.~(5) has the largest effect.
Without it, about a tenth of the triples lose two or more members and the sets gather on the same rare faults: a branch shares nearly twice as many of its pruned faults with another, and the LER of WideBP-150 nearly triples.
Pruning the most probable member instead raises the LER by half and lengthens the mean depth by $44\%$.
A member chosen at random leaves the LER unchanged within the statistics but lengthens the depth, so pruning the least probable member mainly speeds up the convergence of the branches.
Visiting the triples in random order makes the sets overlap more and raises the LER by about a tenth.
Uniformly random sets break Eq.~(5) in a quarter of the triples and leave a fifth of their pruned faults without a substitute; their LER is two-thirds higher with $150$ branches and $4$-fold higher with $30$.
Sets that prune every visited triple whole break Eq.~(5) in every triple they touch and leave $38\%$ of their pruned faults without a substitute; their LER is $7$-fold higher with $150$ branches and $30$-fold higher with $30$, above that of BP.
Every change in LER other than that of the random member is significant (McNemar $p$-value below $0.02$).

\renewcommand{\refname}{Supplementary References}
\FloatBarrier

\vspace{-2.5em}
\begin{thebibliography}{99}
\setlength{\itemsep}{1pt plus 1pt}\setlength{\parsep}{0pt}
\bibitem{Gottesman} Gottesman, D. Stabilizer codes and quantum error correction. PhD thesis, California Institute of Technology (1997).
\bibitem{Terhal} Terhal, B. M. Quantum error correction for quantum memories. \textit{Rev. Mod. Phys.} \textbf{87}, 307--346 (2015).
\bibitem{GidneyEkera} Gidney, C. \& Eker\aa, M. How to factor 2048 bit RSA integers in 8 hours using 20 million noisy qubits. \textit{Quantum} \textbf{5}, 433 (2021).
\bibitem{Beverland} Beverland, M. E. et al. Assessing requirements to scale to practical quantum advantage. Preprint at \url{https://arxiv.org/abs/2211.07629} (2022).
\bibitem{Kitaev} Kitaev, A. Y. Fault-tolerant quantum computation by anyons. \textit{Ann. Phys.} \textbf{303}, 2--30 (2003).
\bibitem{Dennis} Dennis, E., Kitaev, A., Landahl, A. \& Preskill, J. Topological quantum memory. \textit{J. Math. Phys.} \textbf{43}, 4452--4505 (2002).
\bibitem{Fowler} Fowler, A. G., Mariantoni, M., Martinis, J. M. \& Cleland, A. N. Surface codes: towards practical large-scale quantum computation. \textit{Phys. Rev. A} \textbf{86}, 032324 (2012).
\bibitem{GottesmanLDPC} Gottesman, D. Fault-tolerant quantum computation with constant overhead. \textit{Quantum Inf. Comput.} \textbf{14}, 1338--1372 (2014).
\bibitem{Breuckmann} Breuckmann, N. P. \& Eberhardt, J. N. Quantum low-density parity-check codes. \textit{PRX Quantum} \textbf{2}, 040101 (2021).
\bibitem{KovalevPryadko} Kovalev, A. A. \& Pryadko, L. P. Quantum Kronecker sum-product low-density parity-check codes with finite rate. \textit{Phys. Rev. A} \textbf{88}, 012311 (2013).
\bibitem{PanteleevGood} Panteleev, P. \& Kalachev, G. Asymptotically good quantum and locally testable classical LDPC codes. In \textit{Proc. 54th Annual ACM SIGACT Symposium on Theory of Computing} 375--388 (ACM, 2022).
\bibitem{LeverrierZemor} Leverrier, A. \& Z\'emor, G. Quantum Tanner codes. In \textit{Proc. 63rd Annual IEEE Symposium on Foundations of Computer Science} 872--883 (IEEE, 2022).
\bibitem{Mitten} Bhardwaj, A. et al. High-rate qLDPC processors. Preprint at \url{https://arxiv.org/abs/2607.28795} (2026).
\bibitem{Bravyi} Bravyi, S. et al. High-threshold and low-overhead fault-tolerant quantum memory. \textit{Nature} \textbf{627}, 778--782 (2024).
\bibitem{TillichZemor} Tillich, J.-P. \& Z\'emor, G. Quantum LDPC codes with positive rate and minimum distance proportional to the square root of the blocklength. \textit{IEEE Trans. Inf. Theory} \textbf{60}, 1193--1202 (2014).
\bibitem{LeeUltra} Lee, J. Y., Okada, K., Maskara, N., Kasai, K. \& Zhou, H. Design principles for ultra-high-rate quantum codes. Preprint at \url{https://arxiv.org/abs/2609.30069} (2026).
\bibitem{GoogleBelow} Google Quantum AI and Collaborators. Quantum error correction below the surface code threshold. \textit{Nature} \textbf{638}, 920--926 (2025).
\bibitem{Caune} Caune, L. et al. Demonstrating real-time and low-latency quantum error correction with superconducting qubits. \textit{Nat. Commun.} \textbf{17}, 7383 (2026).
\bibitem{YeMegaQuOp} Ye, M., Maksymov, A. \& Delfosse, N. Real-time decoder for a MegaQuOp quantum computer using a single CPU. Preprint at \url{https://arxiv.org/abs/2608.25027} (2026).
\bibitem{Bluvstein} Bluvstein, D. et al. A fault-tolerant neutral-atom architecture for universal quantum computation. \textit{Nature} \textbf{649}, 39--46 (2026).
\bibitem{Battistel} Battistel, F. et al. Real-time decoding for fault-tolerant quantum computing: progress, challenges and outlook. \textit{Nano Futures} \textbf{7}, 032003 (2023).
\bibitem{Skoric} Skoric, L., Browne, D. E., Barnes, K. M., Gillespie, N. I. \& Campbell, E. T. Parallel window decoding enables scalable fault tolerant quantum computation. \textit{Nat. Commun.} \textbf{14}, 7040 (2023).
\bibitem{Valls} Valls, J., Garcia-Herrero, F., Raveendran, N. \& Vasi\'c, B. Syndrome-based min-sum vs OSD-0 decoders: FPGA implementation and analysis for quantum LDPC codes. \textit{IEEE Access} \textbf{9}, 138734--138743 (2021).
\bibitem{Maurer} Maurer, T. et al. Real-time decoding of the gross code memory with FPGAs. Preprint at \url{https://arxiv.org/abs/2510.21600} (2025).
\bibitem{Barter} Barter, D. et al. Machine-learning decoders for fusion-based quantum computing in real time. Preprint at \url{https://arxiv.org/abs/2611.13630} (2026).
\bibitem{Barber} Barber, B. et al. A real-time, scalable, fast and resource-efficient decoder for a quantum computer. \textit{Nat. Electron.} \textbf{8}, 84--91 (2025).
\bibitem{SparseBlossom} Higgott, O. \& Gidney, C. Sparse Blossom: correcting a million errors per core second with minimum-weight matching. \textit{Quantum} \textbf{9}, 1600 (2025).
\bibitem{Tesseract} Aghababaie Beni, L., Higgott, O. \& Shutty, N. Tesseract: a search-based decoder for quantum error correction. Preprint at \url{https://arxiv.org/abs/2503.10988} (2025).
\bibitem{AlphaQubit} Bausch, J. et al. Learning high-accuracy error decoding for quantum processors. \textit{Nature} \textbf{635}, 834--840 (2024).
\bibitem{Gu} Gu, A., Bonilla Ataides, J. P., Lukin, M. D. \& Yelin, S. F. Scalable neural decoders for practical fault-tolerant quantum computation. Preprint at \url{https://arxiv.org/abs/2604.08358} (2026).
\bibitem{QCT} Park, S.-J., Kwak, H.-Y. \& Kim, Y. Qubit-centric transformer for surface code decoding. \textit{Phys. Rev. A} \textbf{114}, 042457 (2026).
\bibitem{LNBP} Kwak, H.-Y., Park, S.-J., Yun, D.-Y., Nachmani, E. \& Kim, J.-W. Logical neural belief propagation for linear-complexity decoding of surface codes. Preprint at \url{https://arxiv.org/abs/2608.27682} (2026).
\bibitem{Gallager} Gallager, R. Low-density parity-check codes. \textit{IRE Trans. Inf. Theory} \textbf{8}, 21--28 (1962).
\bibitem{MacKayNeal} MacKay, D. J. C. \& Neal, R. M. Near Shannon limit performance of low density parity check codes. \textit{Electron. Lett.} \textbf{32}, 1645--1646 (1996).
\bibitem{RichardsonUrbanke} Richardson, T. \& Urbanke, R. \textit{Modern Coding Theory} (Cambridge Univ. Press, Cambridge, 2008).
\bibitem{PoulinChung} Poulin, D. \& Chung, Y. On the iterative decoding of sparse quantum codes. \textit{Quantum Inf. Comput.} \textbf{8}, 987--1000 (2008).
\bibitem{Babar} Babar, Z., Botsinis, P., Alanis, D., Ng, S. X. \& Hanzo, L. Fifteen years of quantum LDPC coding and improved decoding strategies. \textit{IEEE Access} \textbf{3}, 2492--2519 (2015).
\bibitem{RaveendranTrapping} Raveendran, N. \& Vasi\'c, B. Trapping sets of quantum LDPC codes. \textit{Quantum} \textbf{5}, 562 (2021).
\bibitem{Panteleev} Panteleev, P. \& Kalachev, G. Degenerate quantum LDPC codes with good finite length performance. \textit{Quantum} \textbf{5}, 585 (2021).
\bibitem{Roffe} Roffe, J., White, D. R., Burton, S. \& Campbell, E. Decoding across the quantum low-density parity-check code landscape. \textit{Phys. Rev. Res.} \textbf{2}, 043423 (2020).
\bibitem{EBP} Kwak, H.-Y., Park, S.-J., Jung, H., Ha, J. \& Kim, J.-W. Evolutionary BP+OSD decoding for low-latency quantum error correction. \textit{IEEE J. Sel. Areas Commun.} \textbf{44}, 6118--6129 (2026).
\bibitem{AmbiguityClustering} Wolanski, S. \& Barber, B. Ambiguity clustering: an accurate and efficient decoder for qLDPC codes. Preprint at \url{https://arxiv.org/abs/2406.14527} (2024).
\bibitem{LSD} Hillmann, T. et al. Localized statistics decoding for quantum low-density parity-check codes. \textit{Nat. Commun.} \textbf{16}, 8214 (2025).
\bibitem{RelayBP} M\"uller, T. et al. Improved belief propagation is sufficient for real-time decoding of quantum memory. Preprint at \url{https://arxiv.org/abs/2506.01779} (2025).
\bibitem{BeamSearch} Ye, M., Wecker, D. \& Delfosse, N. Beam search decoder for quantum low-density parity-check codes. \textit{PRX Quantum} \textbf{7}, 033002 (2026).
\bibitem{GDG} Gong, A., Cammerer, S. \& Renes, J. M. Toward low-latency iterative decoding of QLDPC codes under circuit-level noise. Preprint at \url{https://arxiv.org/abs/2403.18901} (2024).
\bibitem{BPSF} Wang, M., Li, A. \& Mueller, F. Fully parallelized BP decoding for quantum LDPC codes can outperform BP-OSD. In \textit{Proc. 2026 IEEE International Symposium on High Performance Computer Architecture} 1--14 (IEEE, 2026).
\bibitem{RestartBelief} Valentini, L., Forlivesi, D., Talarico, A. \& Chiani, M. Restart belief: a general quantum LDPC decoder. \textit{IEEE Commun. Lett.} \textbf{30}, 1185--1189 (2026).
\bibitem{AutDEC} Koutsioumpas, S., Sayginel, H., Webster, M. \& Browne, D. E. Automorphism ensemble decoding of quantum LDPC codes. Preprint at \url{https://arxiv.org/abs/2503.01738} (2025).
\bibitem{GARI} Maan, A. S., Garcia Herrero, F. M., Paler, A. \& Savin, V. Decoding correlated errors in quantum LDPC codes. \textit{Nat. Commun.} \textbf{17}, 3965 (2026).
\bibitem{Hocevar} Hocevar, D. E. A reduced complexity decoder architecture via layered decoding of LDPC codes. In \textit{Proc. IEEE Workshop on Signal Processing Systems} 107--112 (IEEE, 2004).
\bibitem{Tandler} Tandler, D., Bezner, P. \& ten Brink, S. Auxiliary nodes for BP decoding of quantum LDPC codes. Preprint at \url{https://arxiv.org/abs/2607.12187} (2026).
\bibitem{Wursthorn} Wursthorn, L. et al. Affine subcode ensemble decoding for degeneracy-aware quantum error correction. Preprint at \url{https://arxiv.org/abs/2605.06547} (2026).
\bibitem{CalderbankShor} Calderbank, A. R. \& Shor, P. W. Good quantum error-correcting codes exist. \textit{Phys. Rev. A} \textbf{54}, 1098--1105 (1996).
\bibitem{Steane} Steane, A. M. Error correcting codes in quantum theory. \textit{Phys. Rev. Lett.} \textbf{77}, 793--797 (1996).
\bibitem{Stim} Gidney, C. Stim: a fast stabilizer circuit simulator. \textit{Quantum} \textbf{5}, 497 (2021).
\bibitem{DelfossePaetznick} Delfosse, N. \& Paetznick, A. Spacetime codes of Clifford circuits. Preprint at \url{https://arxiv.org/abs/2304.05943} (2023).
\bibitem{Derks} Derks, P.-J. H. S., Townsend-Teague, A., Burchards, A. G. \& Eisert, J. Designing fault-tolerant circuits using detector error models. \textit{Quantum} \textbf{9}, 1905 (2025).
\bibitem{Fossorier} Fossorier, M. P. C., Mihaljevi\'c, M. \& Imai, H. Reduced complexity iterative decoding of low-density parity check codes based on belief propagation. \textit{IEEE Trans. Commun.} \textbf{47}, 673--680 (1999).
\bibitem{KuoLai} Kuo, K.-Y. \& Lai, C.-Y. Exploiting degeneracy in belief propagation decoding of quantum codes. \textit{npj Quantum Inf.} \textbf{8}, 111 (2022).
\bibitem{EWAInit} Chen, J., Yi, Z., Liang, Z. \& Wang, X. Improved belief propagation decoding algorithms for surface codes. \textit{IEEE Trans. Quantum Eng.} \textbf{6}, 2100416 (2025).
\bibitem{ChenFossorier} Chen, J. \& Fossorier, M. P. C. Near optimum universal belief propagation based decoding of low-density parity check codes. \textit{IEEE Trans. Commun.} \textbf{50}, 406--414 (2002).
\bibitem{ZhaoUHR} Zhao, C., Duckering, C., Gu, A., Maskara, N. \& Zhou, H. Towards ultra-high-rate quantum error correction with reconfigurable atom arrays. Preprint at \url{https://arxiv.org/abs/2604.16209} (2026).
\bibitem{Cain} Cain, M. et al. Correlated decoding of logical algorithms with transversal gates. \textit{Phys. Rev. Lett.} \textbf{133}, 240602 (2024).
\bibitem{DelfosseHier} Delfosse, N. Hierarchical decoding to reduce hardware requirements for quantum computing. Preprint at \url{https://arxiv.org/abs/2001.11427} (2020).
\bibitem{SmithPredecoder} Smith, S. C., Brown, B. J. \& Bartlett, S. D. Local predecoder to reduce the bandwidth and latency of quantum error correction. \textit{Phys. Rev. Appl.} \textbf{19}, 034050 (2023).
\bibitem{GARIFPGA} B\'ascones, D., Maan, A. S., Savin, V. \& Garcia-Herrero, F. A scalable FPGA architecture for real-time decoding of quantum LDPC codes using GARI. Preprint at \url{https://arxiv.org/abs/2605.01035} (2026).
\bibitem{QEDist} Lee, J. Y. QEDist: practical exact distance certification for stabilizer codes. Preprint at \url{https://arxiv.org/abs/2611.21709} (2026).
\bibitem{LeeGroupValued} Lee, J. Y. Designing group-valued codes with full regular low-weight bases. Preprint at \url{https://arxiv.org/abs/2610.06820} (2026).
\bibitem{ClopperPearson} Clopper, C. J. \& Pearson, E. S. The use of confidence or fiducial limits illustrated in the case of the binomial. \textit{Biometrika} \textbf{26}, 404--413 (1934).
\bibitem{Geiselhart} Geiselhart, M., Elkelesh, A., Ebada, M., Cammerer, S. \& ten Brink, S. Automorphism ensemble decoding of Reed--Muller codes. \textit{IEEE Trans. Commun.} \textbf{69}, 6424--6438 (2021).
\bibitem{ldpcSoftware} Roffe, J. LDPC: Python tools for low density parity check codes. \url{https://pypi.org/project/ldpc/} (2022).
\bibitem{CheckAgnosia} du Crest, J., Garcia-Herrero, F., Mhalla, M., Savin, V. \& Valls, J. Check-agnosia based post-processor for message-passing decoding of quantum LDPC codes. \textit{Quantum} \textbf{8}, 1334 (2024).
\bibitem{Gurobi} Gurobi Optimization, LLC. Gurobi Optimizer Reference Manual, version 14.0. \url{https://www.gurobi.com} (2026).
\bibitem{Knuth} Knuth, D. E. \textit{The Art of Computer Programming, Vol. 3: Sorting and Searching} 2nd edn, Sect. 5.3.3 (Addison-Wesley, Reading, MA, 1998).
\bibitem{HuMinSum} Hu, X.-Y., Eleftheriou, E., Arnold, D.-M. \& Dholakia, A. Efficient implementations of the sum-product algorithm for decoding LDPC codes. In \textit{Proc. IEEE Global Telecommunications Conference (GLOBECOM)} Vol.~2, 1036--1036E (2001).
\end{thebibliography}
\end{document}